\pdfoutput=1

\documentclass[aps,prd,reprint,superscriptaddress,nofootinbib,longbibliography,amsmath,amssymb]{revtex4-2}
\usepackage{graphicx}
\usepackage{booktabs}
\usepackage{xcolor}
\usepackage{hyperref}
\hypersetup{colorlinks=true,linkcolor=blue!50!black,citecolor=blue!50!black,urlcolor=blue!50!black}

\makeatletter\renewcommand{\p@subsection}{}\makeatother
\newcommand{\eps}{\varepsilon}
\newcommand{\half}{\tfrac12}
\newcommand{\dd}{\,d^2r}
\newcommand{\pa}{\partial}
\newcommand{\mpar}{m_\parallel}
\newcommand{\mperp}{m_\perp}
\newcommand{\Dz}{D_0}

\begin{document}

\title{Moduli-space dynamics and the interaction Lagrangian of self-dual Chern--Simons--Higgs vortices}
\author{R.\,J.\ Strilka}
\email{strilkrd@ucmail.uc.edu}
\affiliation{University of Cincinnati, Cincinnati, Ohio, USA}

\begin{abstract}
Two slowly moving self-dual Chern--Simons--Higgs vortices are described by an effective Lagrangian containing a radial mass,
an angular mass and a spin, each a function of the separation. We compute the effective Lagrangian from the field equations at
every separation. At zeroth order in the velocity the two masses are unequal. At first order the fields deform, and the two masses, computed separately for the zeros of the Higgs field, agree to within $0.3\%$ at every separation, as a symmetry of the field equations predicts. The deformation contributes two thirds of the
inertia of a vortex, and the mass rises to $1.15$ times its asymptotic value where the cores overlap. We also derive the
interaction Lagrangian of two distant vortices, which gives the spin, the mass and the low-speed threshold for capture into a bound orbit in closed form. We test both against field simulations. With
no adjustable parameter, the effective Lagrangian reproduces the scattering angles to within $0.05^\circ$ at the two lowest
speeds, for angles from $27^\circ$ to $296^\circ$, and the closed forms reproduce them to within $2.8^\circ$. The effective
Lagrangian also locates the capture threshold. In the simulations a pair arriving from large separation
is captured only within a narrow range of impact parameters, whose upper edge lies within $0.02$ of that threshold. No
simulated pair arriving slowly from large separation comes closer to coincidence than a half-separation of $1.70$.
\end{abstract}
\maketitle

\section{Introduction}
In two space dimensions the action of a gauge field may contain a Chern--Simons term, which gives the
photon a topological mass without a Higgs field~\cite{DJT82}. In the Chern--Simons--Higgs (CSH) model a charged scalar field $\phi$, the Higgs field, is coupled to a gauge field whose action is the Chern--Simons term alone. Gauss's law then sets the magnetic field at each point proportional to the charge density, so the solitons of the model carry charge bound to magnetic flux~\cite{HKP,JW}. Each vortex, a zero of $\phi$ about which the phase winds once, carries one unit of magnetic flux and one unit of charge, and the charge residing in its own flux gives it a spin~\cite{JW}. At the Bogomol'nyi coupling the energy of $n$ static CSH vortices is $2\pi n$ for all positions of the cores, so static vortices exert no force on one another. Two slowly moving vortices therefore interact only through the dependence of their inertia and of their spin on the separation. Both fields are massive, so this interaction is confined to overlapping cores and a slow pair radiates little.

For Abelian Higgs vortices at critical coupling the moduli-space approximation is well established~\cite{Manton,Ruback,Samols}. Recent work has examined the shape mode of an Abelian Higgs vortex, a radial oscillation of its core, and its effect on collisions and on radiation~\cite{KruschReesWinyard2024,AMMW2024,ABMNQ2024}. Distant Abelian Higgs vortices can be replaced by the point sources of the linearized theory that have the same far fields, which give their interaction energy and their metric~\cite{Speight1997,MantonSpeight}. A point-particle description and a perturbative metric have also been obtained from scattering amplitudes~\cite{Jones2023}, and away from critical coupling the interaction energy of two nearly coincident Abelian Higgs vortices varies as the fourth power of their separation~\cite{SpeightWinyard2025}. In the Maxwell--Chern--Simons--Higgs model with a small Chern--Simons coefficient, the field strength of the term linear in the velocity has been argued to be proportional to the Ricci form of the metric, and two vortices admit bound orbits~\cite{CollieTong}. Below critical coupling and at intermediate values of the Chern--Simons coefficient, static vortices of the Maxwell--Chern--Simons--Higgs model form bound states with separated cores~\cite{Leask2026}.

The spin distinguishes the interaction of CSH vortices from that of Abelian Higgs vortices at critical
coupling. Abelian Higgs vortices carry neither charge nor spin, and they emerge from a slow head-on
collision at right angles~\cite{Ruback,Samols}. In the CSH model the spin of $n$ coincident
vortices is proportional to $n^2$~\cite{JW,KimLee}, so two coincident vortices carry twice the
angular momentum of the same two at large separation. A pair approaching coincidence must supply the difference in angular momentum from its orbital motion, and at low speed it cannot do so at any impact parameter~\cite{KimLee}. The pair admits bound orbits about its common center~\cite{Dziarmaga1994,GFMG1999}, which are not confined to short distances~\cite{GFMG1999} and exist because the spin depends on the separation.

For the relative motion of two CSH vortices the effective Lagrangian contains two inertial masses, which form the moduli-space metric, and the spin of the static pair, whose product with the angular velocity is the Magnus term~\cite{KimLee,Nesterov}. Manton's approximation, in which the field keeps its static form while the cores move~\cite{Manton}, yields the masses only in part. Because the Chern--Simons gauge field has no kinetic term, the first-order deformation of the moving field contributes to the masses at the same order as the translation of the static field~\cite{KimLee,Dziarmaga1995}. The spin has been computed as a function of the separation~\cite{KimLee}, and at large separation the effective Lagrangian has been derived in Manton's approximation with a constant mass~\cite{KimMin1992}. At shorter separations the masses have been obtained only near coincidence~\cite{Dziarmaga1994,Nesterov}, and the first-order deformation has been treated only for coincident cores~\cite{Dziarmaga1995}. Recent work lists the numerical computation of every function in the CSH effective Lagrangian as an open problem~\cite{BCM2024}.

In this paper we compute the three functions for two CSH vortices at every separation, with the first-order deformation obtained from the linearized field equations. We derive them in closed form at large separation from the interaction Lagrangian of two point sources, by the method used for Abelian Higgs vortices~\cite{Speight1997,MantonSpeight}. At zeroth order in the velocity the radial and the angular mass are unequal. At first order the fields deform and the two masses become the same at every separation, as Ref.~\cite{Dziarmaga1994} proposed. For the zeros of $\phi$ a symmetry of the field equations predicts this equality, and the masses computed separately for the zeros agree to within $0.3\%$. With no adjustable parameter the equations of motion reproduce the scattering angles of simulations of the full field theory to within $0.05^\circ$ at the two lowest speeds. They also locate the capture threshold for bound orbits, just above the narrow range of impact parameters in which the simulated pair is captured.

\paragraph{Conventions.} We use $f\equiv|\phi|$ (vacuum $f=1$), metric signature
$(+,-,-)$, $\eps^{012}=1$, $D_\mu\phi=(\pa_\mu-iA_\mu)\phi$, and $\kappa=2$
throughout, so that both fields have mass $1$, and lengths are in units of the
corresponding decay length. The half-separation of the two cores is $\rho$.

\section{The Chern--Simons--Higgs model and its self-dual vortices}
\label{sec:model}\label{sec:lagrangian}\label{sec:bps}\label{sec:static}
This section gives the static fields from which the effective Lagrangian is built, the equation that is solved numerically, and the spin. The Lagrangian density of the model~\cite{HKP,JW} is
\begin{equation}
\begin{gathered}
\mathcal L=D_\mu\phi\,\overline{D^\mu\phi}+\frac{\kappa}{2}\eps^{\mu\nu\rho}A_\mu\pa_\nu A_\rho-V(|\phi|),\\
V=\frac{1}{\kappa^2}|\phi|^2\big(|\phi|^2-1\big)^2 ,
\end{gathered}
\label{eq:L}
\end{equation}
in which the term in $\eps^{\mu\nu\rho}$ is the Chern--Simons term and the potential $V$ has two degenerate minima,
the symmetric vacuum $|\phi|=0$ and the broken vacuum $|\phi|=1$. The vortices of this paper are
the topological solitons of the broken vacuum, with $|\phi|\to1$ at infinity. The nontopological
solitons of the symmetric vacuum~\cite{Dunne99} are not considered. With $\phi=fe^{i\theta}$,
$|D_\mu\phi|^2=(\pa_\mu f)^2+f^2(\pa_\mu\theta-A_\mu)^2$. The time component $A_0$ appears
without a time derivative, and varying it yields Gauss's law,
\begin{equation}
\kappa B+2f^2\big(A_0-\dot\theta\big)=0,\qquad B=\eps_{ij}\pa_iA_j ,
\label{eq:gauss}
\end{equation}
which states that the magnetic field at each point is proportional to the charge density there. The charge density
depends on the rate at which the phase rotates. For a static vortex $\dot\theta=0$, and for a moving
vortex Gauss's law adds $\dot\theta$ to $A_0$ (Section~\ref{sec:masses}). The energy is
$E=\int\!\big[|\Dz\phi|^2+|D_i\phi|^2+V\big]\dd$.

For a static field Gauss's law gives $A_0=-\kappa B/2f^2$, and the energy is the integral of two squares plus
the flux,
\begin{equation}
\begin{split}
E&=\int\!\Big[|(D_1+iD_2)\phi|^2+\Big(\tfrac{\kappa B}{2f}+\tfrac1\kappa f(f^2-1)\Big)^2\Big]\dd\\
&\quad+\!\int\! B\dd .
\end{split}
\end{equation}
The flux is $2\pi n$ for winding number $n$, so the energy is at least $2\pi n$, and it equals
$2\pi n$ when both squares vanish,
\begin{equation}
(D_1+iD_2)\phi=0,\qquad B=-\frac{2}{\kappa^2}f^2(f^2-1).
\label{eq:bps}
\end{equation}
These are the self-duality equations~\cite{HKP,JW}, and their solutions are the static vortices of
this paper. Every solution has the energy $2\pi n$ for any placement of the cores, so static
vortices exert no force on one another. Inserting $B$ from Eq.~\eqref{eq:bps} into $A_0=-\kappa B/2f^2$ gives the time
component of the static field,
\begin{equation}
A_0=\frac{f^2-1}{\kappa} .
\label{eq:A0static}
\end{equation}

Let the zeros of $\phi$ lie at $\mathbf q_a$, with $\theta=\sum_a\mathrm{Arg}(\mathbf r-\mathbf q_a)$,
which winds once around each zero. A self-dual solution exists for every placement of the
zeros~\cite{SpruckYang}. The equation $(D_1+iD_2)\phi=0$ yields the gauge field,
\begin{equation}
A_i=\half\eps_{ij}\pa_j\ln\frac{f^2}{Q},\qquad Q=\prod_a|\mathbf r-\mathbf q_a|^2 ,
\label{eq:Ai}
\end{equation}
whose magnetic field is $B=-\half\nabla^2\ln(f^2/Q)$. With the equation for $B$ in Eq.~\eqref{eq:bps}, and with
$\nabla^2\ln Q=4\pi\sum_a\delta(\mathbf r-\mathbf q_a)$, this gives a single equation for the magnitude~\cite{JW,SpruckYang},
\begin{equation}
\nabla^2\ln f^2=f^2(f^2-1)+4\pi\sum_a\delta(\mathbf r-\mathbf q_a)
\qquad(\kappa^2=4).
\label{eq:master}
\end{equation}
The delta functions enforce a zero of $f$ at each core. We factor out the zeros, as in
Ref.~\cite{Nesterov}. The field $\psi=\ln(f^2/Q)$ is smooth everywhere and satisfies
\begin{equation}
\nabla^2\psi=f^2(f^2-1),\qquad f^2=Q\,e^{\psi},
\label{eq:relax}
\end{equation}
which is the equation we solve numerically (Section~\ref{sec:relax}).

The spin of a static pair is its Noether angular momentum $\int\eps_{ij}r_iP_j\dd$, with $P_j$ the
momentum density and $\mathbf r$ measured from the midpoint. Gauss's law reduces $P_j$ on a static
self-dual pair to $\kappa B(\pa_j\theta-A_j)$, so~\cite{JW,KimLee}
\begin{equation}
J(\rho)=\kappa\!\int\eps_{ij}r_i(\pa_j\theta-A_j)\,B\dd ,
\label{eq:J}
\end{equation}
with the overall sign chosen so that $J$ is positive. By Eq.~\eqref{eq:Ai}, $\pa_j\theta-A_j=-\half\eps_{jk}\pa_k\ln f^2$, and by Eq.~\eqref{eq:bps},
$B=(2/\kappa^2)f^2(1-f^2)$. Then
\[
J=\frac1\kappa\!\int(\mathbf r\cdot\nabla f^2)(1-f^2)\dd=-\frac{1}{2\kappa}\!\int\mathbf r\cdot\nabla(1-f^2)^2\dd ,
\]
and an integration by parts with $\nabla\cdot\mathbf r=2$ gives
\begin{equation}
J(\rho)=\frac{1}{\kappa}\!\int\big(1-f^2\big)^2\dd .
\label{eq:Jclosed}
\end{equation}
Near core $a$ write
$\ln f^2=\ln|\mathbf r-\mathbf q_a|^2+u_a$ with $u_a$ regular, and let
$\mathbf c_a=\nabla u_a(\mathbf q_a)$. Two integrations by parts transform
Eq.~\eqref{eq:Jclosed} into
\begin{equation}
J=2\pi\sum_a\big(1+\mathbf q_a\cdot\mathbf c_a\big),
\label{eq:Jlocal}
\end{equation}
so the spin depends only on the field at the cores. Equation~\eqref{eq:Jlocal} is the angular momentum of the static pair given in Ref.~\cite{KimLee} and is
equivalent to the velocity-linear term of Ref.~\cite{Nesterov}. A single vortex
of winding number $n$ has spin $\pi\kappa n^2$~\cite{JW}. At $\kappa=2$ two vortices at large
separation have $J_\infty=4\pi$, and the same two at coincidence, a single vortex of winding number
two, have $J(0)=8\pi$.

\section{The effective Lagrangian of two slowly moving vortices}
\label{sec:effL}\label{sec:magnus}
Slow vortices are described by a Lagrangian for the core positions alone. In the center-of-mass frame the two vortices are located at $\pm\rho(\cos\alpha,\sin\alpha)$. For a pair at rest these points are the zeros of $\phi$, and for a moving pair they are the coordinates $\mathbf X$ of Section~\ref{sec:lag}. The
relative motion therefore has two coordinates, the half-separation $\rho$ and the orientation $\alpha$ of
the line joining the cores. Its Lagrangian has the form~\cite{KimLee,Nesterov,Dziarmaga1995}
\begin{equation}
L_{\rm eff}=\half\big[\mpar(\rho)\dot\rho^2+\mperp(\rho)\rho^2\dot\alpha^2\big]+J(\rho)\dot\alpha .
\label{eq:Leff}
\end{equation}
The term quadratic in the velocities is the kinetic energy, with the radial mass $\mpar$ for
changes of the separation and the angular mass $\mperp$ for rotation of the pair at fixed separation. The two masses
are the components of the moduli-space metric,
$ds^2=\mpar(\rho)\,d\rho^2+\mperp(\rho)\,\rho^2d\alpha^2$, and the moduli space is flat where both
equal the constant $4\pi$. The symmetry of the pair allows the two masses to differ, but for the zeros of $\phi$ the field equations to first order in the velocity predict that they are equal (Section~\ref{sec:firstmass}). The term linear in the velocity is the Magnus term, whose coefficient is
the spin of the static pair, Eq.~\eqref{eq:J}. The Magnus term arises from the Chern--Simons term
once $A_0$ is eliminated~\cite{KimLee,Dziarmaga1995}, and because it is linear in the velocity it
does not appear in the energy. The Magnus term acts on the relative motion as an effective magnetic
field on the moduli space, distinct from the magnetic field $B$ of the vortices.

Interchanging the two vortices leaves the field unchanged, so the space of relative positions is
a cone of deficit angle $\pi$ with its apex at coincidence. The coordinate
$z=\rho^2e^{2i\alpha}$ maps the cone onto a smooth plane with line element
$|dz|^2=4\rho^2(d\rho^2+\rho^2d\alpha^2)$~\cite{Ruback,Samols}. If the metric is smooth in $z$,
then near the apex it is a constant times $|dz|^2$, so both masses vanish as $\rho^2$ with a
common coefficient~\cite{Dziarmaga1994,Nesterov,Dziarmaga1995}.

The Magnus term is a vector potential $\mathcal{A}=J(\rho)\,d\alpha$ on the cone, with field
strength $d\mathcal{A}=(dJ/d\rho)\,d\rho\wedge d\alpha$~\cite{KimLee}. Both fields have mass $1$, so $dJ/d\rho$ decays
exponentially and the Magnus force between distant vortices is exponentially small.

\subsection{Manton's approximation and the static-field masses}
\label{sec:screen}\label{sec:masses}
In Manton's approximation~\cite{Manton} the field at each instant is the static self-dual
solution with its zeros at the instantaneous positions $\mathbf q_a(t)$. Manton's approximation is the zeroth order of
an expansion in powers of the velocity. All time dependence enters through the zeros, so that
$\dot f=\dot q^a\pa_a f$ and $\dot\theta=\dot q^a\pa_a\theta$, where $q^a$ runs over the four
coordinates of the zeros and $\pa_a\equiv\pa/\pa q^a$. Gauss's law, Eq.~\eqref{eq:gauss}, adds
$\dot\theta$ to the static $A_0$ of Eq.~\eqref{eq:A0static}. In
$\Dz\phi=e^{i\theta}\big[\dot f+i(\dot\theta-A_0)f\big]$ the $\dot\theta$ added to $A_0$ cancels the
$\dot\theta$ from the time derivative of the phase, so that $|\Dz\phi|^2=\dot f^2+f^2A_0^2$, with $A_0$ the
static value of Eq.~\eqref{eq:A0static}. The rotation of the phase therefore adds no kinetic energy. The
kinetic energy is then $\int\dot f^2\dd=\half g_{ab}\dot q^a\dot q^b$ with $g_{ab}=2\int\pa_a f\,\pa_b f\dd$, as obtained in Refs.~\cite{KimMin1992,Dziarmaga1994}. It is the quadratic part of the effective Lagrangian of Ref.~\cite{KimLee} with the first-order deformation of $f$ and $A_i$ omitted. For
the relative motion rotational symmetry reduces $g_{ab}$ to the two static-field masses of Manton's approximation,
\begin{equation}
\mpar=2\!\int(\pa_\rho f)^2\dd,\qquad
\mperp=\frac{2}{\rho^2}\!\int(\pa_\alpha f)^2\dd .
\label{eq:masses}
\end{equation}
Rotational symmetry would also allow a cross term in $\dot\rho\,\dot\alpha$, and the Chern--Simons
term, which breaks parity, does not forbid one~\cite{Dziarmaga1995}. The cross term is excluded at
every order because the model is invariant under reflection combined with time reversal, which
preserves the winding, reverses $\dot\rho$ and leaves $\dot\alpha$ unchanged.

The static-field masses of Eq.~\eqref{eq:masses} are not the full inertia of the pair. A single vortex in uniform motion
is the Lorentz boost of the static field, so its inertia is its rest energy $2\pi$. For one vortex,
with magnitude $f_1$, the static-field mass of Eq.~\eqref{eq:masses} is $\int|\nabla f_1|^2\dd=2.144$, slightly more than a third of $2\pi$. The remaining inertia arises from the first-order deformation of the field, which contributes at the
same order in the velocity as the translation of the static field~\cite{KimLee,Dziarmaga1995} (Section~\ref{sec:lag}). As a first approximation we take the
dependence of the masses on $\rho$ from Eq.~\eqref{eq:masses} and their scale from the asymptotic
limit, where the mass of the pair is the sum of two rest masses, $4\pi$. The masses of
Eq.~\eqref{eq:masses} are then multiplied by the constant $2\pi/\int|\nabla f_1|^2\dd=2.93$. We call the metric with these masses the leading-order metric.

\subsection{The first-order deformation of one vortex}
\label{sec:lag}
The true field of a moving vortex differs from the translated static field at first order in the
velocity. We write
\[
\phi=(f+\Delta f)\,e^{i\theta},\qquad A_\mu\to A_\mu+\Delta A_\mu ,
\]
where $f$, $\theta$ and $A_\mu$ are the static fields at the instantaneous positions of the cores,
and $\Delta f$ and $\Delta A_\mu$ are of first order in the velocity. For two vortices the field equations are
linearized about the static pair and integrated against its two zero modes. The integrals give
Newton's law for $\rho$ and $\alpha$, Eq.~\eqref{eq:newton}. The coefficients of the accelerations in Newton's
law are the radial and the angular mass, Eqs.~\eqref{eq:mparint} and~\eqref{eq:mperpint}. Their product does not depend on how
the position of a moving vortex is defined. For the zeros of $\phi$ the two masses are equal, and their common value is the first-order mass $m$ of
Eq.~\eqref{eq:mass}.

\paragraph{One vortex.} One vortex is the case in which the deformation is known exactly, and it shows where the inertia that Manton's approximation misses comes from. A vortex moving along $x$ at speed $\beta$ is the Lorentz boost of the
static vortex. To first order in $\beta$ the boost replaces $x$ by $x-\beta t$, which is the translation
of Manton's approximation, and mixes the potentials, $A_0\to A_0-\beta A_1$ and $A_1\to A_1-\beta A_0$.
The magnitude $f$ is a scalar and changes only at second order, so the deformation of one vortex is
\begin{equation}
\begin{gathered}
\Delta f=0,\qquad \Delta A_0=-\beta A_1,\\
\Delta A_1=-\beta A_0,\qquad \Delta A_2=0 .
\end{gathered}
\label{eq:boostdef}
\end{equation}
Manton's approximation has $\Delta A_0=\dot\theta$, as in Section~\ref{sec:masses}, and omits $\Delta A_1$.

With this deformation the cancellation of $\dot\theta$ in $\Dz\phi$ found in Section~\ref{sec:masses} is incomplete. Gauss's law,
Eq.~\eqref{eq:gauss}, for the moving vortex is
$\kappa(B+\Delta B)+2f^2(A_0+\Delta A_0-\dot\theta)=0$. Subtracting the static law
$\kappa B+2f^2A_0=0$ leaves
\[
\dot\theta-\Delta A_0=\frac{\kappa\,\Delta B}{2f^2} ,\qquad
\Delta B=\pa_x\Delta A_2-\pa_y\Delta A_1 ,
\]
where $\Delta B$ is the magnetic field of the deformation. Equation~\eqref{eq:boostdef} gives
$\Delta B=\beta\,\pa_yA_0$ and Eq.~\eqref{eq:A0static} gives $\pa_yA_0=2f\,\pa_yf/\kappa$, so that
\begin{equation}
\dot\theta-\Delta A_0=\beta\,\frac{\pa_yf}{f} .
\label{eq:mismatch}
\end{equation}
The difference $\dot\theta-\Delta A_0$ vanishes outside the core, where $f$ is constant.

The inertia of one vortex is its rest energy $2\pi$, so the terms of the Lagrangian of second order
in $\beta$ must sum to $\half(2\pi)\beta^2=\pi\beta^2$. With
Eq.~\eqref{eq:boostdef} the second-order Lagrangian of Ref.~\cite{KimLee} reduces, by the first-order field equations, to three terms. Let $r$ be the distance from the zero, so
that $f=f(r)$, $\theta=\mathrm{Arg}(x+iy)$ and, by Eq.~\eqref{eq:Ai},
$A_2=x/r^2-(x/r)f'/f$. The time derivatives are $\dot f=-\beta\,\pa_xf$,
$\dot\theta=-\beta\,\pa_x\theta=\beta y/r^2$ and $\dot A_2=-\beta\,\pa_xA_2$. Then
\[
\begin{aligned}
\int\dot f^2\dd&=\beta^2\!\int(\pa_xf)^2\dd\\
&=\frac{\beta^2}{2}\int|\nabla f|^2\dd=1.07\,\beta^2 ,\\
\int f^2\dot\theta\,\big(\dot\theta-\Delta A_0\big)\dd&=\beta^2\!\int ff'\,\frac{y^2}{r^3}\dd\\
&=\pi\beta^2\!\int_0^\infty\! ff'\,dr=\frac{\pi}{2}\,\beta^2 ,\\
\int\Big({-}\frac{\kappa}{2}\,\dot A_2\,\Delta A_1\Big)\dd&=\frac{\kappa}{2}\,\beta^2\!\int A_2\,\pa_xA_0\dd\\
&=\beta^2\!\int\Big(ff'\,\frac{x^2}{r^3}-f'^2\,\frac{x^2}{r^2}\Big)\dd\\
&=\Big(\frac{\pi}{2}-1.07\Big)\beta^2 .
\end{aligned}
\]
The term in $\dot f^2$ is the kinetic energy of the translated static field and is slightly more than one third of
$\pi\beta^2$. The term in $\dot\theta-\Delta A_0$ follows from Eq.~\eqref{eq:mismatch}, with $f(0)=0$ and
$f(\infty)=1$, and is one half of $\pi\beta^2$. The term in $\dot A_2\,\Delta A_1$ comes from the
Chern--Simons term and is slightly less than one sixth of $\pi\beta^2$. The three sum to $\pi\beta^2$.

\paragraph{The coordinate $\mathbf X$.} In a pair the Magnus force accelerates each vortex at first order in its velocity, so a term in the acceleration enters the Lagrangian at the same order as the kinetic energy. When the velocity $\mathbf v$ of the vortex changes with time, one more term appears. For a general velocity Eq.~\eqref{eq:boostdef} reads
$\Delta A_0=-v_iA_i$ and $\Delta A_i=-v_iA_0$. The Chern--Simons term of the Lagrangian density
contains $-\frac{\kappa}{2}\eps_{ij}\Delta A_i\,\pa_t\Delta A_j$. Since
$\pa_t(v_jA_0)=\dot v_jA_0+v_j\dot A_0$ and $\eps_{ij}v_iv_j=0$, this term is
$-\frac{\kappa}{2}A_0^2\,\eps_{ij}v_i\dot v_j$. By Eq.~\eqref{eq:Jclosed} the integral of
$\frac{\kappa}{2}A_0^2$ over the plane is half the spin of the vortex, which is $\pi$ at $\kappa=2$.
With $\eps_{12}=1$ the term therefore integrates to $-\pi\,\eps_{ij}v_i\dot v_j$, and the Noether
angular momentum of the vortex is $-J$. We measure angles in the sense of the spin, as in
Eq.~\eqref{eq:Leff}, which reverses the sign of $\eps_{ij}$. In that orientation the Lagrangian $L_1$ of a single vortex whose zero is at $\mathbf q$ is, to second order in the velocity,
\begin{equation}
L_1=\half(2\pi)v^2+\pi\,\eps_{ij}v_i\dot v_j .
\label{eq:L1}
\end{equation}
The subscript marks a single vortex, as in $f_1$, and not an order in the velocity. Let $X_i=q_i+\half\eps_{ij}v_j$. Then $\dot X_i=v_i+\half\eps_{ij}\dot v_j$ and
\[
\half(2\pi)\dot{\mathbf X}^2=\half(2\pi)v^2+\pi\,\eps_{ij}v_i\dot v_j+\frac{\pi}{4}\,\dot{\mathbf v}^2 ,
\]
which is $L_1$ up to a term quadratic in the acceleration. In the coordinate $\mathbf X$ the vortex
is therefore a point particle of mass $2\pi$, and $\mathbf X$ is displaced from the zero of $\phi$,
perpendicular to the velocity, by half the speed. Equation~\eqref{eq:L1} is the Lagrangian of a single vortex, so in a pair the displacement of $\mathbf X$ from the zero of $\phi$ follows from Eq.~\eqref{eq:L1} only when the vortices are well separated. Where the cores overlap the displacement is no longer half the speed and depends on the separation, but the scattering angles and the capture threshold depend only on its value at large separation. Equation~\eqref{eq:L1} has the form of the Lagrangian of the
exotic Galilean particle in the plane~\cite{LSZ1997,DuvalHorvathy2000}, with mass $2\pi$ and an acceleration
term whose coefficient $\pi$ is half the spin of the vortex. In that model, too, a position displaced
perpendicular to the velocity moves as a free particle~\cite{LSZ1997}. The effective Lagrangian of
Eq.~\eqref{eq:Leff} is expressed in $\mathbf X$, so the points $\pm\rho(\cos\alpha,\sin\alpha)$ are
the coordinates $\mathbf X$ of the two vortices, and the zeros of $\phi$ lie at those
points only when the pair is at rest. Section~\ref{sec:ueff} uses Eq.~\eqref{eq:L1} for the impact parameter of the incoming pair, and Section~\ref{sec:closedforms} uses it for the masses at large separation.

\subsection{The equation of motion of two vortices}
\label{sec:eom}
\paragraph{The linearized field equations.} For one vortex the boost gives the deformation in closed form, Eq.~\eqref{eq:boostdef}. For two moving vortices $\Delta f$ is not zero, and the deformation must be found from the field equations. Let $\phi$, $A_i$ and $A_0$ of Eqs.~\eqref{eq:Ai}
and~\eqref{eq:A0static} now denote the static pair at $\rho(t)$ and $\alpha(t)$. The field of the moving pair
is this static pair plus a deformation $\Delta=(\Delta\phi,\Delta A_i,\Delta A_0)$, with $\Delta\phi$ complex.
Insert the moving pair into the field equations of Eq.~\eqref{eq:L}, which are the equation for $\phi$,
the two Amp\`ere laws and Gauss's law, and keep the terms of first order in the velocity. These terms
fall into three groups. The terms with no time derivative and no factor of $\Delta$ are the static
field equations, which the static pair satisfies, so they vanish. The terms with no time derivative
and one factor of $\Delta$ are linear in $\Delta$. We write them as $K\Delta$, where the operator $K$ is the
static field equations linearized about the static pair. The remaining terms contain a time
derivative of the fields, and we write them as $T$. The field equations to first order in the
velocity are therefore
\begin{equation}
K\Delta+T=0 ,
\label{eq:twogroups}
\end{equation}
with one row for each field equation. Appendix~\ref{app:lin} gives the field equations and the rows of
$K$ and $T$, and Section~\ref{sec:lagmethod} solves them. Refs.~\cite{KimLee} and~\cite{Dziarmaga1995} give the
corresponding equations with the phase held at its static form. Ref.~\cite{Dziarmaga1995} also retains the
terms in the acceleration.

\paragraph{The gauge.} Adding an infinitesimal gauge transformation to $\Delta$ leaves the physical field unchanged, so Eq.~\eqref{eq:twogroups} does not fix $\Delta$ until a gauge is chosen. For one vortex the phase is held at its static form, $\Delta\phi=\Delta f\,e^{i\theta}$, with $\Delta f=0$. For the pair this form fails at the zeros, where the phase $\theta$ is undefined, so $\Delta\phi$ is represented by its real and imaginary parts, which are smooth there.
The deformation satisfies the gauge condition
\begin{equation}
\mathrm{Im}\big(\bar\phi\,\Delta\phi\big)=\pa_i\Delta A_i ,
\label{eq:gaugecond}
\end{equation}
which renders the deformation orthogonal to every gauge transformation of the static pair, and so removes that freedom.

\paragraph{The time derivatives.} The terms $T$ contain the time derivatives of the moving field. To write them in terms of the motion of the pair, note that the static pair depends on time only through $\rho(t)$ and
$\alpha(t)$. Let $\tau_\rho$ and $\tau_\alpha$ denote its derivatives with respect to $\rho$ and to
$\alpha$,
\[
\tau_\rho=\Big(\frac{\pa\phi}{\pa\rho},\frac{\pa A_i}{\pa\rho},\frac{\pa A_0}{\pa\rho}\Big),\qquad
\tau_\alpha=\Big(\frac{\pa\phi}{\pa\alpha},\frac{\pa A_i}{\pa\alpha},\frac{\pa A_0}{\pa\alpha}\Big) .
\]
The deformation is linear in the velocity, so write it as $\Delta=\Delta_\rho\,\dot\rho+\Delta_\alpha\,\dot\alpha$, where $\Delta_\rho$ and $\Delta_\alpha$ depend on time only through $\rho$ and $\alpha$. To first order in the velocity the first and
second time derivatives of the field of the moving pair are
\begin{gather*}
\tau_\rho\,\dot\rho+\tau_\alpha\,\dot\alpha+\Delta_\rho\,\ddot\rho+\Delta_\alpha\,\ddot\alpha
\quad\text{and}\\
\tau_\rho\,\ddot\rho+\tau_\alpha\,\ddot\alpha+\Delta_\rho\,\dddot\rho+\Delta_\alpha\,\dddot\alpha .
\end{gather*}
Each row of $T$ is linear in the first and the second time derivative of the fields, because the equation for $\phi$ contains the second time derivative and the other field equations contain the first. Let $T^{(1)}$
denote the linear operator that gives the terms with one time derivative and $T^{(2)}$ the linear operator that
gives the term with two time derivatives. Appendix~\ref{app:lin} gives their components. Then
\begin{equation}
\begin{aligned}
T&=T^{(1)}\tau_\rho\,\dot\rho+T^{(1)}\tau_\alpha\,\dot\alpha
+\big(T^{(2)}\tau_\rho+T^{(1)}\Delta_\rho\big)\ddot\rho\\
&\quad+\big(T^{(2)}\tau_\alpha+T^{(1)}\Delta_\alpha\big)\ddot\alpha\\
&\quad+T^{(2)}\Delta_\rho\,\dddot\rho+T^{(2)}\Delta_\alpha\,\dddot\alpha .
\end{aligned}
\label{eq:Texpand}
\end{equation}
Each term is proportional to a velocity, an acceleration or a time derivative of an acceleration.

\paragraph{The zero modes.} Equation~\eqref{eq:twogroups} cannot be solved for $\Delta$ for an arbitrary $T$, because $K$ has zero modes. Moving or rotating the static pair, or changing its gauge, leaves a static solution, so $K$ sends the corresponding changes of the fields to zero. Equation~\eqref{eq:twogroups} then has a solution only if $T$ is orthogonal to each zero mode, and these conditions are the equations of motion of the pair. The static pair satisfies the static field equations at every $\rho$ and
$\alpha$. Since $K$ is the derivative of those equations with respect to the fields, differentiating them with respect to $\rho$ and to $\alpha$ gives
\[
K\tau_\rho=0,\qquad K\tau_\alpha=0 ,
\]
so that $\tau_\rho$ and $\tau_\alpha$ are zero modes of $K$. A gauge transformation of the static
pair, $(i\chi\phi,\pa_i\chi,0)$ for any function $\chi$, is also a zero mode of $K$. The zero modes $\tau_\rho$ and $\tau_\alpha$ do not satisfy the gauge condition of Eq.~\eqref{eq:gaugecond}. With $\phi=f\,e^{i\theta}$ and $\pa_iA_i=0$, $\tau_\rho$ gives $\mathrm{Im}(\bar\phi\,\pa_\rho\phi)-\pa_i\pa_\rho A_i=f^2\pa_\rho\theta$, and subtracting the gauge transformation with $\chi_\rho$ changes this by $f^2\chi_\rho-\nabla^2\chi_\rho$. The zero modes
used below are $\zeta_\rho=\tau_\rho-(i\chi_\rho\phi,\pa_i\chi_\rho,0)$ and
$\zeta_\alpha=\tau_\alpha-(i\chi_\alpha\phi,\pa_i\chi_\alpha,0)$, where $\chi_\rho$ solves
\[
-\nabla^2\chi_\rho+f^2\chi_\rho=f^2\,\pa_\rho\theta ,
\]
and $\chi_\alpha$ solves the same equation with $\pa_\alpha\theta$. Then $\zeta_\rho$ and $\zeta_\alpha$ satisfy Eq.~\eqref{eq:gaugecond}, as the deformation does, and they are smooth at the zeros, where $\pa_\rho\theta$ is singular but $f^2\pa_\rho\theta$ is not.

\paragraph{The equation of motion.} Multiplying Eq.~\eqref{eq:twogroups} by a zero mode and integrating over the plane removes the term $K\Delta$, which contains the unknown deformation. Let the dot denote the sum over the fields,
$\zeta\cdot T=\mathrm{Re}(\bar\zeta_\phi T_\phi)+\zeta_iT_i+\zeta_0T_0$, and likewise for
$\zeta\cdot K\Delta$. Multiply Eq.~\eqref{eq:twogroups} by a zero mode $\zeta$ and integrate over the
plane,
\[
\int\zeta\cdot K\Delta\dd+\int\zeta\cdot T\dd=0 .
\]
The operator $K$ is the second variation of the action, so that for any two sets of functions
$\zeta$ and $\Delta$ the difference $\zeta\cdot K\Delta-\Delta\cdot K\zeta$ is the divergence $\pa_iW_i$
of a current $W_i$, given in Appendix~\ref{app:lin}. Each term of $W_i$ contains one factor of a zero mode. The zero modes are smooth and decay
exponentially, and the deformation does not grow at large distance. The integral of $\pa_iW_i$
over the plane therefore vanishes, and with $K\zeta=0$
\[
\int\zeta\cdot K\Delta\dd=\int\Delta\cdot K\zeta\dd=0 .
\]
The integrals of Eq.~\eqref{eq:twogroups} against the two zero modes therefore reduce to

\begin{equation}
\int\zeta_\rho\cdot T\dd=0,\qquad\int\zeta_\alpha\cdot T\dd=0 .
\label{eq:solvability}
\end{equation}
The zero modes are the two directions in which the static pair can move without changing its energy, so the field equations along them contain no restoring force. Instead they constrain the motion. $T$ contains the velocities and the accelerations of the pair, Eq.~\eqref{eq:Texpand}, and Eqs.~\eqref{eq:solvability} require its components along the two zero modes to vanish. Otherwise no deformation $\Delta$ would satisfy the field equations. The two conditions fix the two accelerations in terms of the velocities, which is Newton's law for $\rho$ and $\alpha$.

\paragraph{The radial and the angular mass.} Equations~\eqref{eq:solvability} hold for the actual motion of the pair. To read the masses from them, we compare them with the equations of motion of Eq.~\eqref{eq:Leff}, in which each mass multiplies an acceleration and $dJ/d\rho$ multiplies a velocity. Static vortices exert no force on one another, and the Magnus force is linear in the velocity, so to first order in the velocity each acceleration is proportional to a velocity. Insert Eq.~\eqref{eq:Texpand} in Eq.~\eqref{eq:solvability}. Write $\ddot\rho=a_\rho\dot\alpha$ and $\ddot\alpha=a_\alpha\dot\rho$, with $a_\rho$ and
$a_\alpha$ functions of $\rho$ to be determined, so that $\dddot\rho=a_\rho a_\alpha\dot\rho$ and
$\dddot\alpha=a_\alpha a_\rho\dot\alpha$, and the third derivatives in Eq.~\eqref{eq:Texpand} are also proportional to the velocities. The same form, with the time derivative of the acceleration kept, is used in Ref.~\cite{Dziarmaga1995}, where the accelerations were obtained only for coincident cores. By the invariance of the model under reflection combined with time reversal (Section~\ref{sec:masses}), the integral of
$\zeta_\rho\cdot T$ has no term in $\dot\rho$ and the integral of $\zeta_\alpha\cdot T$ has no term in
$\dot\alpha$. The integral of $\zeta_\rho\cdot T$ is then $\dot\alpha$ times
\begin{equation}
\begin{split}
&\int\zeta_\rho\cdot T^{(1)}\tau_\alpha\dd
+a_\rho\Big[\int\zeta_\rho\cdot\big(T^{(2)}\tau_\rho+T^{(1)}\Delta_\rho\big)\dd\\
&\qquad+a_\alpha\int\zeta_\rho\cdot T^{(2)}\Delta_\alpha\dd\Big] .
\end{split}
\label{eq:projrho}
\end{equation}
The terms with one time derivative arise from the part of the Lagrangian that is linear in the
velocity, so the integral of $\zeta_\rho\cdot T^{(1)}\tau_\alpha$ is the field strength of the Magnus term, $dJ/d\rho$
(Section~\ref{sec:magnus}). Unlike the masses, $J$ has no correction at first order. The velocity-linear term contains the static
fields alone, and the first-order deformation enters only the term quadratic in the
velocity~\cite{KimLee,Dziarmaga1995}. The term in square brackets multiplies the acceleration $a_\rho\dot\alpha=\ddot\rho$, and
it defines the radial mass,
\begin{equation}
\begin{split}
\mpar&=-\int\zeta_\rho\cdot\big(T^{(2)}\tau_\rho+T^{(1)}\Delta_\rho\big)\dd\\
&\quad-a_\alpha\int\zeta_\rho\cdot T^{(2)}\Delta_\alpha\dd .
\end{split}
\label{eq:mparint}
\end{equation}
The zero mode of the rotation yields in the same way
\begin{equation}
\begin{split}
\mperp\rho^2&=-\int\zeta_\alpha\cdot\big(T^{(2)}\tau_\alpha+T^{(1)}\Delta_\alpha\big)\dd\\
&\quad-a_\rho\int\zeta_\alpha\cdot T^{(2)}\Delta_\rho\dd .
\end{split}
\label{eq:mperpint}
\end{equation}
Equations~\eqref{eq:mparint} and~\eqref{eq:mperpint} contain the whole inertia. With these definitions Eq.~\eqref{eq:solvability} becomes
\begin{equation}
\mpar\ddot\rho=\frac{dJ}{d\rho}\,\dot\alpha,\qquad
\mperp\rho^2\ddot\alpha=-\frac{dJ}{d\rho}\,\dot\rho ,
\label{eq:newton}
\end{equation}
which is the equation of motion of Eq.~\eqref{eq:Leff} to first order in the velocity. With the acceleration neglected, Eq.~\eqref{eq:twogroups} reduces to the first-order field equations of the
second-order Lagrangian of Ref.~\cite{KimLee}. Section~\ref{sec:lagmethod} solves Eq.~\eqref{eq:twogroups}, with the gauge condition of Eq.~\eqref{eq:gaugecond}, for $\Delta_\rho$ and $\Delta_\alpha$ at each separation. The accelerations $a_\rho$ and $a_\alpha$ are fixed by setting Eq.~\eqref{eq:projrho} and its counterpart for the rotation to zero, and the masses are then the integrals of Eqs.~\eqref{eq:mparint} and~\eqref{eq:mperpint}.

\subsection{The first-order mass}
\label{sec:firstmass}
If the two masses are equal, one mass describes both motions of the pair. Whether they are equal can be asked only for a stated position, because the two masses depend on what is meant by the position of a moving vortex. Let
\[
\rho'=\rho+k_1\,\rho\dot\alpha,\qquad \alpha'=\alpha+k_2\,\dot\rho/\rho ,
\]
with $k_1$ and $k_2$ any functions of $\rho$, be a position displaced from $(\rho,\alpha)$ in proportion to the velocity. To first
order in the velocity $\ddot\alpha=a_\alpha\dot\rho$ and $\ddot\rho=a_\rho\dot\alpha$, so that
\[
\dot\rho'=\big(1+k_1\rho\,a_\alpha\big)\,\dot\rho,\qquad
\dot\alpha'=\big(1+k_2\,a_\rho/\rho\big)\,\dot\alpha .
\]
Equation~\eqref{eq:newton} keeps its form in $\rho'$ and $\alpha'$, but one mass is multiplied by the ratio of the factors $1+k_1\rho\,a_\alpha$ and $1+k_2\,a_\rho/\rho$ and the
other is divided by that ratio. The product $\mpar\mperp$ is therefore the same for every definition of the position, and the ratio of the masses is not. We ask the question for the zeros of $\phi$.

For the zeros of $\phi$ the field equations to first order in the velocity fix the ratio, through a symmetry. The two functions
\[
D_0\phi+\frac i\kappa\,(f^2-1)\,\phi\qquad\text{and}\qquad(D_1+iD_2)\phi
\]
vanish for a static pair, by Eqs.~\eqref{eq:bps} and~\eqref{eq:A0static}, and are of first order in the velocity for a pair in slow motion. To that
order the field equations are linear in both and do not contain the complex conjugate of either (Appendix~\ref{app:form}).
Multiplying both functions by $i$ therefore turns one motion of the pair into another.

To see what the new motion is, look at a zero of $\phi$. At a zero only the time derivative of $\phi$ remains in the first function, because $\phi$ vanishes there. Let the zero move with velocity $\mathbf v$, so that $\pa_t\phi=-(v_1\pa_1+v_2\pa_2)\phi$ there. The static pair has $\pa_2\phi=i\,\pa_1\phi$ at the zero, by Eq.~\eqref{eq:bps}, so that the first function is
\[
-(v_1\pa_1+v_2\pa_2)\phi=-(v_1+iv_2)\,\pa_1\phi .
\]
Multiplying it by $i$ rotates the velocity of each zero by $90^\circ$. For Abelian Higgs vortices the same rotation of the velocities makes the two masses of the relative
motion equal~\cite{Samols}. Here the rotation replaces $\dot\rho$ by $-\rho\dot\alpha$ and $\rho\dot\alpha$ by $\dot\rho$, so it turns a change of separation into a rotation of the pair, and the equation for $\ddot\rho$ in Eqs.~\eqref{eq:newton} becomes $\mpar\rho^2\ddot\alpha=-(dJ/d\rho)\,\dot\rho$. The rotated motion satisfies the field equations, so it must also obey the equation for $\ddot\alpha$ in Eqs.~\eqref{eq:newton}, $\mperp\rho^2\ddot\alpha=-(dJ/d\rho)\,\dot\rho$. The two agree only if the two masses are equal, because $dJ/d\rho$ is not zero at any separation computed. For the positions of the zeros
\begin{equation}
\mpar=\mperp=m,\qquad m=\sqrt{\mpar\,\mperp} ,
\label{eq:mass}
\end{equation}
and the product under the root may be evaluated with any definition of the position. The solver of Section~\ref{sec:lagmethod} uses its own definition of the position, for which the two masses differ, and their product gives $m$. We call $m$ the first-order mass. The effective Lagrangian of Eq.~\eqref{eq:Leff} is written in the coordinate $\mathbf X$, not in the zeros, so the masses it needs are those of $\mathbf X$. At large separation the coordinate $\mathbf X$ of Eq.~\eqref{eq:L1} is displaced from each zero by half the speed for both motions, so its two masses also equal $m$. Where the cores overlap we assume that $\mathbf X$ is still displaced from the zeros by the same distance for both motions, and that Eq.~\eqref{eq:Leff} holds in $\mathbf X$ with no acceleration term. Its two masses then equal $m$. This assumption is not derived from the field equations, and the simulations of Section~\ref{sec:results} test it.

With this assumption the moduli-space metric is $ds^2=m(\rho)\,(d\rho^2+\rho^2d\alpha^2)$. A metric of this form is unchanged when every velocity is rotated by $90^\circ$, so it is Hermitian. The metric of a generalized Abelian Higgs model that has the static energy of the Chern--Simons--Higgs model, and so its static vortices, but a different kinetic energy and no spin, is also Hermitian~\cite{GFMG1999}.

The first-order factor is the ratio of the first-order mass $m$ to a static-field mass of
Eq.~\eqref{eq:masses}. In the leading-order metric both static-field masses are multiplied by the constant $2.93$ of Section~\ref{sec:masses}, on the assumption that the first-order
factor is the same for both masses at every separation. The computed
factor does not require that assumption. We call the metric with $\mpar=\mperp=m$ the first-order metric.

\subsection{The effective potential and the capture threshold}
\label{sec:ueff}
Capture and the bound orbit are seen most simply in the radial motion alone. The angle $\alpha$ does not appear in Eq.~\eqref{eq:Leff}, so its conjugate momentum,
$M=\pa L_{\rm eff}/\pa\dot\alpha=\mperp\rho^2\dot\alpha+J(\rho)$, is conserved. It is the total angular momentum of the
effective theory, the orbital part plus the spin. The total angular momentum of the
field theory, $L$, is the Noether angular momentum that defines the spin, evaluated on the evolving field, and the field equations
conserve it. With $\dot\alpha=(M-J)/\mperp\rho^2$ the energy, in which the Magnus term does not appear, depends only on the
separation and its rate of change and contains an effective potential~\cite{Nesterov},
\begin{equation}
\begin{gathered}
E=\half\,\mpar(\rho)\,\dot\rho^2+U_{\rm eff}(\rho),\\
U_{\rm eff}(\rho)=\frac{\big(M-J(\rho)\big)^2}{2\,\mperp(\rho)\,\rho^2},
\end{gathered}
\label{eq:veff}
\end{equation}
which is the kinetic energy of orbital motion with angular momentum $M-J(\rho)$. $U_{\rm eff}$ is never
negative, and it vanishes where $M=J(\rho)$. Because $J$ falls from $8\pi$ to $4\pi$ as the cores
separate, for every $M$ between $4\pi$ and $8\pi$ there is a separation at which $M=J(\rho)$. At
smaller separation the potential rises without limit, because $\mperp\rho^2$ vanishes as $\rho^4$
near coincidence, and forms an inner wall. At larger separation the potential rises to a barrier and
then falls to zero. The potential is therefore a well with an outer barrier. With $J$ held constant
the potential has no well. It is then the centrifugal barrier of an ordinary particle, and there is no bound orbit. The
difference of $4\pi$ between $J(0)$ and $J_\infty$ must be supplied or removed by the orbital
motion. The capture and the bound orbit of Sections~\ref{sec:veff} and~\ref{sec:boundorbit} are
consequences of the difference $J(0)-J_\infty$.

To compare with the simulations, $E$ and $M$ must be expressed through the speed and impact parameter of the zeros. Let $b$ be the impact parameter of the zeros of $\phi$ for two vortices arriving from large separation,
each with speed $\beta$. By Eq.~\eqref{eq:L1} the coordinate $\mathbf X$ of each vortex is displaced from its
zero by half its speed, in opposite directions for the two vortices, so that the impact parameter of
the coordinates is $b+\beta$. The pair therefore has kinetic energy $2\cdot\half(2\pi)\beta^2$, orbital
angular momentum $2\cdot(2\pi)\beta\cdot(b+\beta)/2$ and spin $J_\infty=4\pi$, so that
\begin{equation}
E=\half(4\pi)\beta^2,\qquad M=\half(4\pi)\beta(b+\beta)+4\pi .
\label{eq:incoming}
\end{equation}
The angular momentum $L$ of
the field of two boosted vortices, $\gamma\big(\half(4\pi)\beta b+4\pi\big)$ with
$\gamma=(1-\beta^2)^{-1/2}$, equals this $M$ to second order in $\beta$.
The barrier rises with $b$, so at each speed there is one impact parameter, the capture
threshold, at which the incoming energy equals the maximum of the barrier. Below the threshold
the pair crosses the barrier, moves inward to the inner wall, and returns, while above the threshold
it turns around outside the barrier. Energy is conserved in the moduli-space approximation, so a pair that crosses the barrier always returns. In the field theory the pair loses a small amount of energy inside the barrier. Just below the threshold the pair crosses with almost no energy above the maximum of the barrier, so this small loss prevents the pair from returning.

\section{The interaction Lagrangian at large separation}
\label{sec:tails}
The functions computed at every separation need a check that does not rely on the simulations, and the capture threshold at low speed needs a formula. Both come from large separation, where all three functions of Eq.~\eqref{eq:Leff} have closed forms, and the interaction Lagrangian of two moving vortices yields all three. The first step is the far field of one vortex. Away from its core the field of a vortex is
close to the vacuum, where $f^2=e^{\ln f^2}\approx1+\ln f^2$, so that $f^2(f^2-1)\approx\ln f^2$ and
Eq.~\eqref{eq:master} linearizes to $\nabla^2\ln f^2=\ln f^2$. The solution of the linearized equation that decays away from the core is
\begin{equation}
\ln f^2\;\longrightarrow\;\Lambda\,K_0(r),\qquad \Lambda=-12.478 ,
\label{eq:far}
\end{equation}
where $r$ is the distance from the core and the value of $\Lambda$ is obtained from the radial
equation for one vortex. Here and below $K_0$, $K_1$, and $I_1$ are modified Bessel functions. As for Abelian Higgs vortices~\cite{Speight1997,MantonSpeight}, we assume that two well-separated vortices interact as the point sources of the linearized
theory that have the same far fields. The interaction Lagrangian of two vortices a distance $r$
apart, moving with velocities $\mathbf v_1$ and $\mathbf v_2$, is then to second order in the velocities
\begin{equation}
\begin{split}
L_{\rm int}&=-\frac\pi2\,\Lambda^2K_0(r)\,|\mathbf v_1-\mathbf v_2|^2\\
&\quad+\pi \Lambda^2K_1(r)\,\eps_{ij}\,\hat e_i\,(v_2-v_1)_j ,
\end{split}
\label{eq:Lint}
\end{equation}
where $\hat{\mathbf e}$ is the unit vector from vortex~1 to vortex~2. The term in $K_0$ cancels when the motion is expressed in the coordinate $\mathbf X$ of Eq.~\eqref{eq:L1}
(Section~\ref{sec:closedforms}), and the term in $K_1$ is the Magnus term of
Eq.~\eqref{eq:Leff} at large separation. Equation~\eqref{eq:Lint} and the closed forms obtained
from it contain no number other than $\Lambda$.

\subsection{Two vortices as point sources of the linearized theory}
\label{sec:pointsources}

Far from its core a vortex is close to the vacuum, so two distant vortices are described by the theory linearized about the vacuum. Near the vacuum the theory describes a scalar field and a vector field, both of mass $1$. In the gauge
in which the phase vanishes, with $f=1+\eta$, $|D_\mu\phi|^2=\pa_\mu\eta\,\pa^\mu\eta+(1+\eta)^2A_\mu A^\mu$ and, at $\kappa=2$,
$V=\tfrac14(1+\eta)^2\big((1+\eta)^2-1\big)^2=\eta^2+O(\eta^3)$. To second order in $\eta$ and $A_\mu$,
Eq.~\eqref{eq:L} is therefore the Lagrangian of the linearized theory,
\begin{equation}
L_{\rm lin}=\pa_\mu\eta\,\pa^\mu\eta-\eta^2+\eps^{\mu\nu\rho}A_\mu\pa_\nu A_\rho+A_\mu A^\mu ,
\label{eq:Llin}
\end{equation}
in which the last term is $f^2(\pa_\mu\theta-A_\mu)^2$ of Section~\ref{sec:lagrangian} at $f=1$ and
$\theta=0$. With a source $s$ for $\eta$ and a conserved current $(j_0,j_i)$ for $A_\mu$, coupled as
$\eta s-j_0A_0-j_iA_i$, the field equations are
\begin{equation}
\begin{gathered}
2(\pa_t^2-\nabla^2+1)\eta=s,\qquad
2B+2A_0=j_0,\\
2\eps_{ij}(\pa_jA_0-\pa_tA_j)-2A_i=j_i .
\end{gathered}
\label{eq:lineq}
\end{equation}

\paragraph{The far fields of a static vortex.} To find the point source that reproduces a vortex, its far field is first written in the variables of Eq.~\eqref{eq:Llin}. With $f=1+\eta$, $\ln f^2=2\eta$ to first order,
so Eq.~\eqref{eq:far} yields $\eta=\half\Lambda K_0(r)$. The static value of the time component, Eq.~\eqref{eq:A0static},
$A_0=\half(f^2-1)$, is $\eta$ to first order. In the gauge in which the phase vanishes the gauge
field of Eq.~\eqref{eq:Ai} becomes $A_i=\half\eps_{ij}\pa_j\ln f^2$. The far fields are
therefore
\[
\eta=\half\Lambda\,K_0(r),\quad A_0=\half\Lambda\,K_0(r),\quad
A_i=\half\Lambda\,\eps_{ij}\pa_jK_0(r) .
\]

\paragraph{The point source.} Because $(-\nabla^2+1)K_0(r)=2\pi\,\delta(\mathbf r)$, these fields satisfy Eqs.~\eqref{eq:lineq} with
\[
s=2\pi\Lambda\,\delta(\mathbf r),\qquad j_0=2\pi\Lambda\,\delta(\mathbf r),\qquad j_i=0 ,
\]
so the far field of a vortex is the field of a point source at its core. The strength of the
point source for the scalar field is the scalar charge of the vortex, and its strength for the
vector field is the Chern--Simons charge. Both equal $2\pi\Lambda$. The far field of a vortex moving at velocity
$\mathbf v$ is the field of the same source in motion. The source $s$ is a Lorentz scalar density, so a moving
source has the factor $\sqrt{1-v^2}$, and $(j_0,j_i)$ is a current, so it has the spatial part
$j_0v_i$,
\[
s=2\pi\Lambda\sqrt{1-v^2}\,\delta,\qquad j_0=2\pi\Lambda\,\delta,\qquad
j_i=2\pi\Lambda\,v_i\,\delta ,
\]
with the delta function at the position of the vortex.

The metric of
two distant Abelian Higgs vortices has been obtained by expanding the interaction of two point sources, each a scalar charge and a magnetic dipole, to second order in their velocities~\cite{MantonSpeight}. The same method applies here in two steps, which find first the fields of one slowly moving source and then the interaction of two sources.

\paragraph{The fields of a slowly moving source.} The interaction Lagrangian to second order in the velocities needs the field of each moving source to the same order. Let $\mathcal D=-\nabla^2+1$. Its inverse has
the kernel $G_1=K_0(r)/2\pi$, and $\mathcal D^{-2}$ has the kernel $G_2=r\,K_1(r)/4\pi$. The field
of a moving source depends on time only through the position of the source, so a time derivative
is of first order in the velocity, and to second order
$(\mathcal D+\pa_t^2)^{-1}=\mathcal D^{-1}-\mathcal D^{-2}\pa_t^2$. The equation for $\eta$ in
Eqs.~\eqref{eq:lineq} then yields
\[
\eta=\half\big(\mathcal D^{-1}-\mathcal D^{-2}\pa_t^2\big)s .
\]
To obtain one equation for $A_0$, the Amp\`ere law is decoupled from $A_i$. The divergence of the Amp\`ere law of Eqs.~\eqref{eq:lineq}, with Gauss's law, $2B+2A_0=j_0$, and the
conservation of the current, yields $\pa_iA_i=\pa_tA_0$, and the curl of the Amp\`ere law then yields
$2(\mathcal D+\pa_t^2)A_0=j_0+\eps_{ij}\pa_ij_j$. To second order, and away from the source,
\begin{gather*}
A_0=\half\big(\mathcal D^{-1}-\mathcal D^{-2}\pa_t^2\big)j_0+\half\mathcal D^{-1}\eps_{ij}\pa_ij_j ,\\
A_i=(1-\pa_t^2)\,\eps_{ij}\pa_jA_0+\pa_t\pa_iA_0 ,
\end{gather*}
where the expression for $A_i$ is the Amp\`ere law solved by iteration.

\paragraph{The interaction terms.} When the fields satisfy the field equations, the Lagrangian with its sources reduces to half the source term, $\half\eta s-\half(j_0A_0+j_iA_i)$, up to a total derivative, because the Lagrangian is quadratic in the fields.
The interaction Lagrangian consists of the terms in which the source of one vortex multiplies the
field of the other. Because each source is a delta function, each of these terms is the field of one vortex
evaluated at the position of the other. That field moves with its source, so a time derivative of it becomes $-\mathbf v\cdot\nabla$, where $\mathbf v$
is the velocity of the source and the accelerations are neglected.

\paragraph{The scalar part.} Vortex~2 contributes half its source $s_2$ times the field $\eta_1$ of vortex~1 at its position. With $s_1=2\pi\Lambda\sqrt{1-v_1^2}\,\delta$ and $\pa_t^2\to(\mathbf v_1\cdot\nabla)^2$, the field of a slowly moving source is
\[
\eta_1=\half\big(\mathcal D^{-1}-\mathcal D^{-2}\pa_t^2\big)s_1=\pi\Lambda\sqrt{1-v_1^2}\,\big[G_1-(\mathbf v_1\cdot\nabla)^2G_2\big] ,
\]
so that
\[
\half s_2\eta_1=\pi^2\Lambda^2\sqrt{1-v_1^2}\sqrt{1-v_2^2}\,\big[G_1-(\mathbf v_1\cdot\nabla)^2G_2\big] .
\]
Vortex~1 contributes the same with $\mathbf v_2$ in place of $\mathbf v_1$. To second order in the velocities
\[
\sqrt{1-v_1^2}\sqrt{1-v_2^2}=1-\half v_1^2-\half v_2^2 ,
\]
which matters only on the term in $G_1$, because the terms in $G_2$ are already of second order. With $G_1=K_0/2\pi$, the scalar part of two vortices a distance $r$ apart, moving with velocities $\mathbf v_1$ and $\mathbf v_2$, is
\[
\pi\Lambda^2\Big[\big(1-\half v_1^2-\half v_2^2\big)K_0
-\pi\big((\mathbf v_1\cdot\nabla)^2+(\mathbf v_2\cdot\nabla)^2\big)G_2\Big] ,
\]
where $K_0$ and $G_2$ are evaluated at the separation $r$.

\paragraph{The vector part.} With $j_0^{(1)}=2\pi\Lambda\,\delta$ and $j_i^{(1)}=2\pi\Lambda\,(v_1)_i\,\delta$, the fields of a slowly moving source give
\[
A_0^{(1)}=\pi\Lambda\big[G_1-(\mathbf v_1\cdot\nabla)^2G_2+\eps_{ij}(v_1)_j\,\pa_iG_1\big] ,
\]
and, to the first order that is needed because $j_i$ is already of first order,
\[
A_i^{(1)}=\pi\Lambda\big[\eps_{ij}\pa_jG_1-(v_1)_i\,G_1\big]
\]
away from the source, where $\nabla^2G_1=G_1$ has been used. Vortex~2 contributes $-\half j_0^{(2)}A_0^{(1)}-\half j_i^{(2)}A_i^{(1)}$, and vortex~1 the same with the labels exchanged. With $G_1=K_0/2\pi$ and $\nabla G_1=-K_1\hat{\mathbf e}/2\pi$, the term $j_0A_0$ gives
\[
\begin{split}
&-\pi\Lambda^2K_0+\pi^2\Lambda^2\big((\mathbf v_1\cdot\nabla)^2+(\mathbf v_2\cdot\nabla)^2\big)G_2\\
&\quad-\frac\pi2\Lambda^2K_1\,\eps_{ij}\hat e_i(v_2-v_1)_j ,
\end{split}
\]
whose terms in $G_2$ are those of the scalar part with the opposite sign, because the vector field couples with the opposite sign in $\eta s-j_0A_0-j_iA_i$. The term $j_iA_i$ gives
\[
\pi\Lambda^2\,\mathbf v_1\cdot\mathbf v_2\,K_0-\frac\pi2\Lambda^2K_1\,\eps_{ij}\hat e_i(v_2-v_1)_j .
\]
The two terms in $K_1$ add to the single term $-\pi\Lambda^2K_1\,\eps_{ij}\hat e_i(v_2-v_1)_j$.

\paragraph{Removing a total derivative.} The terms in $G_2$ simplify because the separation of the sources changes at the rate $\mathbf v_2-\mathbf v_1$. The quantity
$\big((\mathbf v_1-\mathbf v_2)\cdot\nabla\big)^2G_2$ is therefore the second time derivative of $G_2$, and it can be removed from the Lagrangian as a total time derivative. With the identity
$(\mathbf v_1\cdot\nabla)^2+(\mathbf v_2\cdot\nabla)^2
=\big((\mathbf v_1-\mathbf v_2)\cdot\nabla\big)^2+2\,v_1^iv_2^j\,\pa_i\pa_j$, this leaves the scalar part $L_\eta$ and the vector part $L_A$ of the interaction Lagrangian,
\begin{align}
L_\eta&=\pi \Lambda^2\Big[\big(1-\half v_1^2-\half v_2^2\big)K_0
-2\pi\,v_1^iv_2^j\,\pa_i\pa_jG_2\Big],\\
L_A&=\pi \Lambda^2\Big[-K_0+2\pi\,v_1^iv_2^j\,\pa_i\pa_jG_2+\mathbf v_1\cdot\mathbf v_2\,K_0\Big]\nonumber\\
&\quad-\pi \Lambda^2K_1\,\eps_{ij}\hat e_i(v_2-v_1)_j ,\label{eq:LA}
\end{align}
where $K_1$ is evaluated at $r$ and a term that is nonzero only where the sources coincide has been omitted.

\paragraph{The sum.} When $L_\eta$ and $L_A$ are added, the terms in $G_2$ cancel. The static terms also cancel, so static
vortices exert no force on each other. The sum $L_\eta+L_A$ is the interaction Lagrangian of Eq.~\eqref{eq:Lint}. The velocity-linear term
has the sign of Eq.~\eqref{eq:LA} in the conventions of Eq.~\eqref{eq:L}, while Eq.~\eqref{eq:Lint} is written with the sign of $J$ chosen positive, as in Eq.~\eqref{eq:J}.

\subsection{Closed forms for the spin, the masses and the capture threshold}
\label{sec:closedforms}
\paragraph{The spin and the masses.} To compare Eq.~\eqref{eq:Lint} with Eq.~\eqref{eq:Leff}, it is written in the coordinates of the pair and then in the coordinate $\mathbf X$. For the pair at $\mp\rho(\cos\alpha,\sin\alpha)$, $r=2\rho$ and
$\mathbf v_2-\mathbf v_1=2\dot\rho\,\hat{\mathbf e}+2\rho\dot\alpha\,\hat{\mathbf e}_\perp$, with $\hat{\mathbf e}_\perp$ perpendicular to
$\hat{\mathbf e}$, so that $\eps_{ij}\hat e_i(v_2-v_1)_j=2\rho\dot\alpha$. The term in $K_1$ of Eq.~\eqref{eq:Lint} is therefore
$2\pi\Lambda^2\rho K_1(2\rho)\,\dot\alpha=[J(\rho)-4\pi]\,\dot\alpha$ with
\begin{equation}
J(\rho)=4\pi+2\pi \Lambda^2\,\rho\,K_1(2\rho) .
\label{eq:Jtail}
\end{equation}
The velocities in Eq.~\eqref{eq:Lint} are those of the zeros of $\phi$, whereas Eq.~\eqref{eq:Leff} is expressed in the coordinate
$\mathbf X$ of Eq.~\eqref{eq:L1}. In that coordinate the term in $K_0$ of Eq.~\eqref{eq:Lint} cancels. The change of coordinate transforms the term in $K_1$ into itself plus $\frac\pi2\Lambda^2K_0(r)\,|\mathbf v_1-\mathbf v_2|^2$, up to
a total time derivative, and this added term is the negative of the term in $K_0$. With the kinetic energy of two free
vortices of mass $2\pi$, the two masses of Eq.~\eqref{eq:Leff} at large separation are therefore
\begin{equation}
\mpar=\mperp=4\pi\qquad(\rho\gg1) ,
\label{eq:mtail}
\end{equation}
with no term of first order in $K_0(2\rho)$.

\paragraph{The spin from the static pair.} The closed form of the spin also follows from the static pair alone, without the point sources, which checks the point-source assumption for the spin. By Eq.~\eqref{eq:Jlocal} the spin needs only the gradient $\mathbf c_a$ of $u_a$ at each core. At large separation $u_a$ is the far field of the other vortex, Eq.~\eqref{eq:far}, modified by the core of vortex~$a$, and the argument of Ref.~\cite{MantonSpeight} for Abelian Higgs vortices applies without change. Only the dipole part of the other far field has a gradient at the core. By the addition theorem for $K_0$, expanded about core~1 the far field of vortex~2 has the dipole part
\[
2\Lambda\,K_1(2\rho)\,I_1(r)\cos\vartheta ,
\]
where $r$ is the distance from core~1 and $\vartheta$ the angle from the direction of core~2. A single vortex responds to a field $I_1(r)\cos\vartheta$ with the gradient $-\Lambda/4$ at its core, because the translation of the vortex solves the same linearized equation and the Wronskian of the two solutions is constant. Hence
\[
\mathbf q_a\cdot\mathbf c_a=\half\Lambda^2\rho\,K_1(2\rho) ,
\]
and Eq.~\eqref{eq:Jlocal} gives $J=2\pi\sum_a(1+\mathbf q_a\cdot\mathbf c_a)=4\pi+2\pi\Lambda^2\rho\,K_1(2\rho)$, which is Eq.~\eqref{eq:Jtail}. At large separation Ref.~\cite{Nesterov} used the product of two single vortices, which omits the response of the core and would give the spin of Eq.~\eqref{eq:Jtail} the constant $4\pi|\Lambda|=157$ in place of $2\pi\Lambda^2=978$.

\paragraph{The capture threshold.} Equations~\eqref{eq:veff}, \eqref{eq:incoming}, \eqref{eq:Jtail} and~\eqref{eq:mtail} yield the capture threshold at low speed in closed form. A pair of energy $E$ reaches the separation $\rho$
only if $E$ is at least $U_{\rm eff}(\rho)$. Take $E$ and $M$ from Eq.~\eqref{eq:incoming} and $\mperp=4\pi$ from Eq.~\eqref{eq:mtail}. Then $E\ge U_{\rm eff}(\rho)$ reads
\[
2\pi\beta^2\ge\frac{\big(M-J(\rho)\big)^2}{8\pi\rho^2} .
\]
At separations larger than the separation at which $M=J(\rho)$, the angular momentum $M$ exceeds $J(\rho)$, so the condition is $M-J(\rho)\le4\pi\beta\rho$, and with $M=2\pi\beta(b+\beta)+4\pi$ it becomes
\[
b+\beta\le2\rho+\frac{J(\rho)-4\pi}{2\pi\beta} .
\]
The right-hand side attains its minimum at the top of the barrier, $\rho_*$. The condition must hold at every separation on the way in, so the pair crosses the barrier if $b+\beta$ is less than that minimum, and the threshold $b_{\rm c}$ is the minimum minus $\beta$. With $J$ from Eq.~\eqref{eq:Jtail} and
$d[\rho K_1(2\rho)]/d\rho=-2\rho K_0(2\rho)$, the minimum lies where $2-2\Lambda^2\rho K_0(2\rho)/\beta=0$. There $\Lambda^2\rho_*/\beta=1/K_0(2\rho_*)$, so the term $(J-4\pi)/2\pi\beta=\Lambda^2\rho_*K_1(2\rho_*)/\beta$ becomes $K_1(2\rho_*)/K_0(2\rho_*)$, and
\begin{equation}
\Lambda^2\rho_*K_0(2\rho_*)=\beta,\qquad
b_{\rm c}=2\rho_*+\frac{K_1(2\rho_*)}{K_0(2\rho_*)}-\beta .
\label{eq:bc}
\end{equation}
As $\beta\to0$ the threshold $b_{\rm c}$ grows as $\ln(1/\beta)$.
Section~\ref{sec:massresults} and Table~\ref{tab:bcap} compare Eqs.~\eqref{eq:Jtail},
\eqref{eq:mtail}, and~\eqref{eq:bc} with the computed functions and thresholds, and
Section~\ref{sec:lawscatter} compares the trajectories with the field simulations.

\section{Numerical methods}
\label{sec:numerics}
\subsection{Static pairs, static-field masses and the spin}\label{sec:relax}\label{sec:massmethod}\label{sec:checks}\label{sec:Jmethod}
Every function of Eq.~\eqref{eq:Leff} is built from the static pair, so the static pair is computed first at each separation. We solve Eq.~\eqref{eq:relax} for the static pair by the monotone iteration of
Ref.~\cite{SpruckYang}, on a periodic box of side $72$ with lattice spacing $a=1/16$. As in
Ref.~\cite{SpruckYang}, we write
\begin{equation}
f^2=e^{w}\prod_a\frac{d_a^2}{1+d_a^2},
\qquad d_a=|\mathbf r-\mathbf q_a| ,
\label{eq:wdef}
\end{equation}
so that the unknown $w$ is finite everywhere and small far from the cores. Equation~\eqref{eq:relax} then becomes
\[
\nabla^2w=N(w)+S ,
\]
where $N=f^2(f^2-1)$ and $S=\sum_a4/(1+d_a^2)^2$.
Each step of the iteration solves $(\nabla^2-c)\,w_{\rm new}=N(w)+S-cw$ by Fourier transform. The constant $c=2$ exceeds $1$, the largest value of $dN/dw=f^2(2f^2-1)$ for $f^2\le1$, so the iteration converges monotonically.
We compute at 107 separations, from $\rho=0.3$ to $9.0$ in steps of $0.1$, refined to $0.05$ between $2.3$ and
$4.2$, where $\mpar$ has its maximum.

The spin is the integral of Eq.~\eqref{eq:Jclosed} over the static pair, while the static-field masses of Eq.~\eqref{eq:masses} require the derivatives of $f$ with respect to $\rho$ and $\alpha$.
For these derivatives the product in Eq.~\eqref{eq:wdef} is differentiated in closed form, and $w$ by a centered difference between pairs
with every core displaced by $\pm\delta$ in $\rho$ or by $\pm\delta/\rho$ in $\alpha$, with $\delta=0.0025$.
The constant $\Lambda$
of Eq.~\eqref{eq:far} is obtained by solving the radial form of Eq.~\eqref{eq:master} for one
vortex as a boundary-value problem and dividing $\ln f^2$ by $K_0(r)$.

The masses change by at most $0.02\%$ when $\delta$ is halved or
the lattice spacing is changed to $1/20$, and the spin changes by less than
$10^{-6}$ when the lattice spacing is changed or the side of the box is doubled.

\subsection{Numerical solution for the first-order deformation}
\label{sec:lagmethod}
The first-order masses need the deformations $\Delta_\rho$ and $\Delta_\alpha$ at each separation. The linearized equations of Section~\ref{sec:eom} are solved on a square lattice of spacing
$0.10$, with derivatives evaluated by Fourier transform. The box has side $28.8$ for $\rho\le2.5$ and
is enlarged with the separation so that each core lies at least $11.9$ from the nearest wall. Once the static pair has been computed on the same lattice, the unknowns are $\Delta\phi$, $\Delta A_i$ and $\Delta A_0$, in the gauge of
Eq.~\eqref{eq:gaugecond}, for the change of separation and for the rotation. The two sets of
equations are coupled through the accelerations, so they are solved simultaneously by the minimal residual method.

The accelerations $a_\rho$ and $a_\alpha$ enter the equations and are
also determined by them, so we iterate. Starting from trial values, we compute the deformation, evaluate the accelerations for which Eq.~\eqref{eq:projrho} and its counterpart for the rotation
vanish, and repeat until the accelerations so computed differ from the trial values by less than $2\times10^{-4}$ of their size. The masses are then the integrals of
Eqs.~\eqref{eq:mparint} and~\eqref{eq:mperpint}.

Adding a zero mode to a deformation leaves Eq.~\eqref{eq:twogroups} unchanged, so the solution is rendered unique by requiring the Higgs part of each deformation to be
orthogonal to the Higgs parts of the zero modes of the static pair. The position that this condition selects is displaced from the zeros of $\phi$ in proportion to the velocity. Where the
cores overlap, the displacement for a rotation differs from the displacement for a change of separation, so
the two masses are unequal. At $\rho=3$ the radial mass is $1.46$ times $4\pi$ and the angular mass $0.90$ times $4\pi$. The displacement of each zero is $-\Delta\phi/\pa_1\phi$ at the zero, and we use it to convert the two masses to the positions of the zeros. The first-order mass $m$ of Eq.~\eqref{eq:mass} is evaluated as $\sqrt{\mpar\mperp}$.

Changing the lattice spacing to $0.125$ or to $0.08$ alters the masses at $\rho=2$, $3$ and $4$ by
less than $10^{-5}$ in units of $4\pi$. At large separation both masses equal $4\pi$ to within $2\times10^{-6}$.
Claude (Anthropic) wrote the code of this solver.

\subsection{Trajectories of the effective Lagrangian}
\label{sec:integrate}
The trajectories are obtained by integrating the Euler--Lagrange equations of
Eq.~\eqref{eq:Leff},
\begin{equation}
\begin{gathered}
\dot\alpha=\frac{M-J}{m\rho^2},\\
\ddot\rho=\rho\,\dot\alpha^2+\frac1{2m}\frac{dm}{d\rho}\big(\rho^2\dot\alpha^2-\dot\rho^2\big)+\frac1m\frac{dJ}{d\rho}\,\dot\alpha ,
\end{gathered}
\label{eq:motion}
\end{equation}
where $m$ is the first-order mass of Fig.~\ref{fig:lagfactor}(a), $J$ is the spin of Fig.~\ref{fig:lagfactor}(c) and $M$ is the conserved angular momentum.
A pair whose zeros have impact parameter $b$ in the field simulation has impact parameter $b+\beta$ in Eq.~\eqref{eq:motion} (Section~\ref{sec:ueff}).
We integrate with an adaptive Runge--Kutta method from $\rho=8$, with the energy and the angular momentum of Eq.~\eqref{eq:incoming}, until the pair returns to $\rho=8$.
The functions $m$ and $J$ are cubic splines through the $107$ computed points. The equations of motion of the leading-order metric, with its two masses, are integrated in the same way.

\subsection{Simulations of the full field theory}
\label{sec:fieldsim}
To test the effective Lagrangian, we solve the full field equations for two colliding vortices and compare the paths of the vortices with those of the effective Lagrangian. The unknowns are the Higgs field $\phi$ and the two components $A_1$ and $A_2$ of the gauge field. The time component $A_0$ is fixed by the choice of gauge. We take $A_0=(|\phi|^2-1)/2$, the value it has for a static vortex. The field equations are then
\[
\begin{gathered}
\pa_t^2\phi=(D_1-iD_2)(D_1+iD_2)\phi+i(2|\phi|^2-1)\,\pa_t\phi ,\\
\pa_tA_1=\mathrm{Re}\big[\bar\phi\,(D_1+iD_2)\phi\big],\\
\pa_tA_2=\mathrm{Im}\big[\bar\phi\,(D_1+iD_2)\phi\big] ,
\end{gathered}
\]
where $D_i=\pa_i-iA_i$. The first equation advances the Higgs field in time, and the other two advance the gauge field. They are exact, so they hold at any speed. A static vortex has $(D_1+iD_2)\phi=0$, and its fields are then constant in time.

The fields are stored on a square lattice of spacing $0.16$. The derivatives in space are eighth-order centered differences, which use four lattice points on each side. The fields are advanced in time by the fourth-order Runge--Kutta method in steps of $0.064$. Waves radiated in the collision would reflect from the walls and return to the vortices, so $\pa_t\phi$ and $(D_1+iD_2)\phi$ are damped in a layer of width $W$ at each wall. The damping rate is
\begin{equation}
\sigma(d)=\Big(\frac{W-d}{W}\Big)^2\qquad(d<W),
\label{eq:sponge}
\end{equation}
where $d$ is the distance to the wall. The damping therefore rises smoothly from zero at the inner edge of the layer to its full strength at the wall. Claude (Anthropic) wrote the code.

Each vortex starts at $x=\pm8$, $y=\pm b/2$ and is boosted along $x$ toward the other at speed $\beta$. The initial Higgs field is the product of the Higgs fields of the two boosted vortices~\cite{Strilka2012}, and the initial gauge field is the sum of their gauge fields. The impact parameter $b$ is positive when the orbital angular momentum of the incoming pair is parallel to the spin. The position of a vortex is the zero of $\phi$, which we record throughout the collision. The scattering angle is the angle through which the velocity of a vortex has turned, measured in the sense of the spin. A pair that passes without deflection has an angle of $0^\circ$, and a pair that returns along its line of approach has an angle of $180^\circ$. The outgoing velocity is found by fitting a straight line to the path over the window in which the distance between the vortices grows from $16$ to $18$. Moving this window by two units changes the angle by at most $0.02^\circ$ at the three lower speeds and by $0.7^\circ$ at $\beta=0.2$. A pair is captured if it has not separated again by $t=900$.

The capture runs are much longer, and two small terms are added to their equations. With $A_0=(|\phi|^2-1)/2$ the curl-free part of the gauge field grows steadily around a bound pair, and the gradient of the phase of $\phi$ grows with it until the lattice can no longer resolve the gradient. Ripples of the size of the lattice spacing $a$ then appear, and Gauss's law fails. The first term smooths the ripples. It adds $-(0.1/256a)\,\delta^8$ to the time derivatives of $\pa_t\phi$ and $(D_1+iD_2)\phi$, where $\delta^8$ is the sum of the eighth differences along $x$ and $y$. The second keeps Gauss's law. It adds $-0.02\,\eps_{ij}\pa_jC$ to $\pa_tA_i$, where
\[
C=2B+|\phi|^2(|\phi|^2-1)-2\,\mathrm{Im}(\bar\phi\,\pa_t\phi)
\]
vanishes when Gauss's law holds. In every capture run $\big(\int C^2\dd\big)^{1/2}$ stays below $0.002$.

The two terms do not change the orbit. The simulation of Ref.~\cite{Strilka2012} needs neither, because it computes the gauge field from Gauss's law at every time step, so Gauss's law holds throughout. It is less accurate, with leapfrog time stepping and second-order differences in space, but it followed the captured pair at $\beta=0.2$ to $t=900$ without the two terms. The turning points of the pair are the same in both simulations, and the periods agree to $0.3\%$.

The scattering runs use a lattice of side $44.16$ with $W=4$, and the capture runs a lattice of side $48$ with $W=7$. In the scattering runs the energy is conserved to about one part in $10^5$. With a coarser lattice of spacing $0.2$ at the same time step the angles change by less than $0.001^\circ$.

Reference~\cite{Strilka2012} reported scattering angles at these speeds and impact parameters and a captured pair at $\beta=0.2$, $b=8.3$. The present values replace them.

\section{Results}
\label{sec:results}

\subsection{The masses and the spin as functions of the separation}
\label{sec:massresults}
\begin{figure}[tbp]\centering
\includegraphics{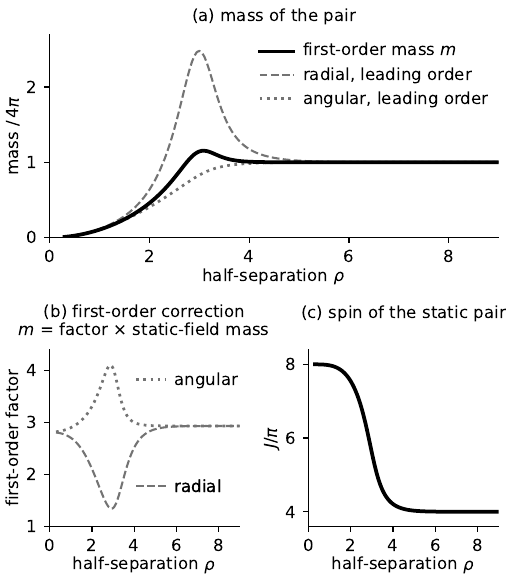}
\caption{The masses of the moduli-space metric and the spin of the static pair as functions of the half-separation
$\rho$. (a) The first-order mass $m$, with the radial mass $\mpar$ and the angular mass $\mperp$ at leading order, in units of $4\pi$. The masses at leading order are the static-field masses of Eq.~\eqref{eq:masses} multiplied by $2.93$. The first-order mass is the
same for both motions. (b) The first-order factor of each mass, $m$ divided by the static-field mass of Eq.~\eqref{eq:masses}. The static field alone contributes
about a third of the inertia, so the factor is $2.93$ at large separation. (c) The spin $J$ in units of $\pi$, from $8\pi$ at coincidence to
$4\pi$ at large separation. Claude (Anthropic) wrote the scripts that draw this and the other figures, which the author designed.}
\label{fig:lagfactor}
\end{figure}

Figure~\ref{fig:lagfactor} shows the masses and the spin, and Table~\ref{tab:main} lists their values at ten separations. At large separation each vortex is a free
particle of rest mass $2\pi$, so the relative motion is free on a flat plane with mass $4\pi$.
The moduli space is curved only for half-separations $\rho\lesssim4$, where the cores
share a single region of depressed $|\phi|$.

The radial and the angular mass are computed separately, from Eqs.~\eqref{eq:mparint} and~\eqref{eq:mperpint}. For the positions of the zeros they agree to within $0.3\%$ at all 107 separations, as Eq.~\eqref{eq:mass} predicts. Their common value $m$ has its maximum, $1.15$ times $4\pi$, at $\rho=3.1$, and is within $1\%$ of $4\pi$ from $\rho=4$ outward. The leading-order metric has two unequal masses where the cores overlap, because changing the separation
rearranges the magnitude of $\phi$ across the whole region of overlap, while rotating the pair displaces that region
without changing it. The leading-order radial mass is therefore the larger of the two, and it reaches $2.48$ times $4\pi$.
The first-order deformation contributes more inertia to the rotation than to the change of separation, and the total is the same for both
motions. The first-order factor, Fig.~\ref{fig:lagfactor}(b), reaches a minimum of $1.34$ for the radial mass and a maximum of $4.10$ for the angular mass.
It is $2.93$ from $\rho=6.5$ outward, as the inertia of two free vortices requires.

The spin falls steeply from $8\pi$ to $4\pi$ where the cores overlap, as in the numerical curve of Ref.~\cite{KimLee}. The field strength of the Magnus term, $|dJ/d\rho|$, is largest at $\rho=2.9$, close to the separation at which the first-order mass is largest. The curvature of the moduli space is positive between $\rho=2.5$ and $3.3$ and negative elsewhere, while $dJ/d\rho$ is negative at every separation. The field strength of the Magnus term is therefore not proportional to the Ricci form of the metric, as it has been argued to be in the Maxwell--Chern--Simons--Higgs model with a small Chern--Simons coefficient~\cite{CollieTong}.

\begin{table}[htbp]\centering\small
\begin{tabular}{c cc c c}
\toprule
&\multicolumn{2}{c}{leading order}&first order&\\
\cmidrule(lr){2-3}\cmidrule(lr){4-4}
$\rho$&$\mpar/4\pi$&$\mperp/4\pi$&$m/4\pi$&$(J-4\pi)/4\pi$\\
\midrule
0.5&0.03&0.03&0.03&100\%\\
1.0&0.12&0.11&0.11&99\%\\
2.0&0.64&0.41&0.46&88\%\\
2.5&1.45&0.61&0.79&71\%\\
3.0&2.48&0.83&1.14&40\%\\
3.5&1.61&0.95&1.06&15\%\\
4.0&1.18&0.98&1.01&5\%\\
5.0&1.02&1.00&1.00&1\%\\
6.0&1.00&1.00&1.00&0\%\\
9.0&1.00&1.00&1.00&0\%\\
\bottomrule
\end{tabular}

\caption{The radial and angular masses of the leading-order metric and the first-order mass $m$ at ten separations, in units of the asymptotic
value $4\pi$. The column $(J-4\pi)/4\pi$ is the excess of the
spin of the static pair over its asymptotic value, as a fraction of its total excess at
coincidence.}
\label{tab:main}
\end{table}

At large separation the computed functions agree with the closed forms of the interaction
Lagrangian. The excess of the spin over $4\pi$ agrees with
Eq.~\eqref{eq:Jtail} to $1.3\%$ at $\rho=5$ and to $0.04\%$ at $\rho=7$. The first-order mass is within $0.02\%$ of $4\pi$ at $\rho=5$, as Eq.~\eqref{eq:mtail} requires.

Near coincidence the first-order mass vanishes as $\rho^2$, as smoothness in $z$ requires.

\subsection{Scattering angles from the effective Lagrangian}
\label{sec:scatter}
\begin{table}[h]\centering\small
\begin{tabular}{c ccc}
\toprule
&\multicolumn{3}{c}{largest deviation (deg)}\\
\cmidrule(lr){2-4}
$\beta$&leading order&first order&interaction Lagrangian\\
\midrule
$0.025$&1.87&0.04&1.37\\
$0.05$&3.57&0.03&2.80\\
$0.1$&6.95&1.66&9.09\\
$0.2$&14.09&14.06&25.81\\
\bottomrule
\end{tabular}
\caption{The largest deviation between the scattering angles of the equations of motion and of the field simulation at each speed, over the fourteen impact parameters of Table~\ref{tab:scatter}. The leading-order metric uses the constant factor $2.93$, and the first-order metric uses the first-order factor of Fig.~\ref{fig:lagfactor}(b). The interaction Lagrangian uses the closed forms of Eqs.~\eqref{eq:Jtail} and~\eqref{eq:mtail}.}
\label{tab:rms}
\end{table}

\begin{figure}[tbp]\centering
\includegraphics{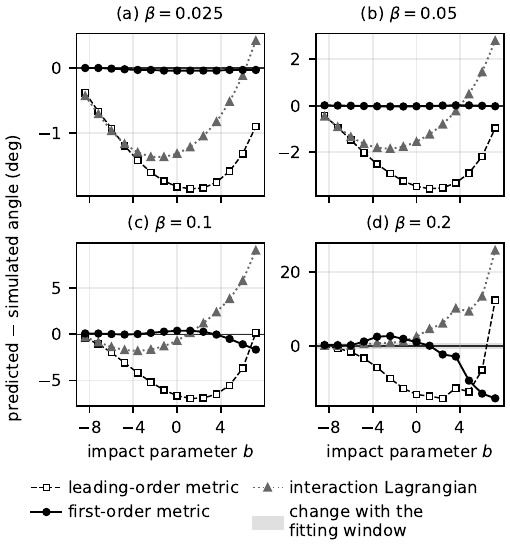}
\caption{The scattering angle predicted by the equations of motion minus the simulated angle, at the
fourteen impact parameters of Table~\ref{tab:scatter}, for the leading-order metric, the first-order metric
and the interaction Lagrangian. The gray band is the change of the simulated angle when its fitting window
is moved by two units.}
\label{fig:scatdev}
\end{figure}

Figure~\ref{fig:scatdev} shows the difference between the predicted and the simulated angle at every
impact parameter and speed. Table~\ref{tab:rms} gives the largest deviation for each prediction, and
Table~\ref{tab:scatter} lists the angles of the simulation and of the two metrics. The equations of motion contain no adjustable parameter, so every angle is a prediction.

\begin{figure}[tbp]\centering
\includegraphics{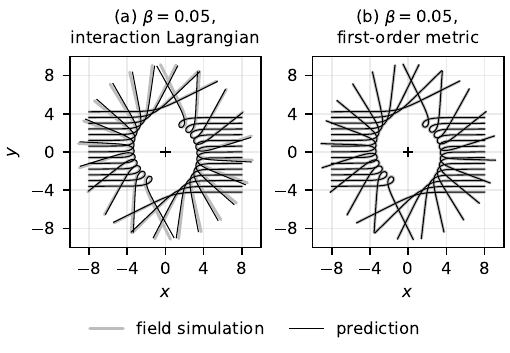}
\caption{The paths of both vortices at $\beta=0.05$ and the fourteen impact parameters of
Table~\ref{tab:scatter}, over those of the field simulation. (a) The interaction Lagrangian, with
the closed forms of Eqs.~\eqref{eq:Jtail} and~\eqref{eq:mtail}. (b) The effective Lagrangian with the first-order metric. Both start from the positions and
speed of each simulation. The paths are those of the zeros of $\phi$. The two vortices enter along
$y=\pm b/2$, and the spin is counterclockwise. The cross marks the center of mass.}
\label{fig:lawpaths}
\end{figure}

Positive and negative impact parameters give different angles because the
Chern--Simons term breaks parity. Reflecting the collision reverses the orbital angular
momentum but not the spin. The angular momentum $M$ of Eq.~\eqref{eq:incoming} therefore lies above the
asymptotic spin for positive $b$ and below it for negative $b$. Only when $M$ lies above the asymptotic spin can $M-J(\rho)$ vanish and the pair reach the well. The Magnus force then rotates the pair in the sense of its
orbital motion, and the closest approach is smaller. For $b=+3.6$ and larger impact parameters the paths form loops (Fig.~\ref{fig:lawpaths}). The captured pair of Section~\ref{sec:boundorbit} repeats such a loop on every oscillation.

At $\beta=0.025$ the largest deviation is $1.87^\circ$ with the leading-order metric and $0.04^\circ$ with the first-order metric, over angles ranging from $35^\circ$ to $283^\circ$. At
$\beta=0.05$ the largest deviation is $3.57^\circ$ with the leading-order metric and $0.03^\circ$ with the first-order metric. With $b$ in place of $b+\beta$ in Eq.~\eqref{eq:incoming}, the two deviations of the first-order metric become $0.62^\circ$ and $1.43^\circ$.
Every trajectory at $\beta=0.025$ turns around outside $\rho=3.4$, so the agreement at that speed tests
the mass and the spin only outside that separation. At $\beta=0.05$ the trajectory that comes closest reaches the separation at which the first-order mass is largest.

At $\beta=0.1$ and $0.2$ the deviations are larger. Those of the first-order metric are largest at the
larger impact parameters, where the closest approach is smaller. At $\beta=0.2$ the turning points at positive impact parameter lie inside the separation at which the first-order mass is largest, and the moduli-space approximation is at the limit of its validity. The first-order metric is more accurate than the leading-order metric at eleven of the fourteen impact parameters at that speed, but less accurate at $b=-8.4$, $+6.0$ and $+7.2$.

\subsection{Scattering angles and paths from the interaction Lagrangian}
\label{sec:lawscatter}
The interaction Lagrangian of Section~\ref{sec:tails} is tested on the same runs. Equation~\eqref{eq:motion} was integrated with the spin of Eq.~\eqref{eq:Jtail} and the mass $4\pi$ of Eq.~\eqref{eq:mtail}. The resulting paths stay close to those of the simulation (Fig.~\ref{fig:lawpaths}(a)).
The largest deviation of the scattering angle is
$1.37^\circ$ at $\beta=0.025$ and $2.80^\circ$ at $0.05$, less than with the leading-order metric
(Table~\ref{tab:rms}). At $\beta=0.1$ and $0.2$ the pair comes closer than the separations at which the closed forms hold, and the largest deviations are $9.1^\circ$ and $26^\circ$. With the first-order metric the paths at $\beta=0.05$ lie on those of the simulation (Fig.~\ref{fig:lawpaths}(b)).

\subsection{Capture of the pair into a bound orbit}
\label{sec:veff}
\begin{table}[htbp]\centering\footnotesize\setlength{\tabcolsep}{4pt}
\begin{tabular}{c ccc c}
\toprule
& \multicolumn{3}{c}{capture threshold} & \\
$\beta$ & \shortstack{leading-order\\metric} & \shortstack{first-order\\metric} & Eq.~\eqref{eq:bc} & \shortstack{captured in the\\field theory at}\\
\midrule
$0.025$ & $10.411$ & $10.428$ & $10.403$ & $\cdots$\\
$0.05$ & $9.661$ & $9.699$ & $9.647$ & $\cdots$\\
$0.1$ & $8.881$ & $8.970$ & $8.863$ & $8.94$ to $8.96$\\
$0.15$ & $8.400$ & $8.547$ & $8.382$ & $8.48$, $8.52$, $8.53$\\
$0.2$ & $8.039$ & $8.250$ & $8.025$ & $8.20$ to $8.24$\\
\bottomrule
\end{tabular}
\unskip
\caption{The capture threshold with the leading-order metric, with the first-order metric and from the
closed form of Eq.~\eqref{eq:bc}, beside the impact parameters at which the simulated pair is captured.
The threshold is the impact parameter at which the incoming energy equals the maximum of the outer
barrier. Capture was sought at the three highest speeds. Captured means that the pair has not separated again by $t=900$.}
\label{tab:bcap}
\end{table}
\begin{figure}[tbp]\centering
\includegraphics{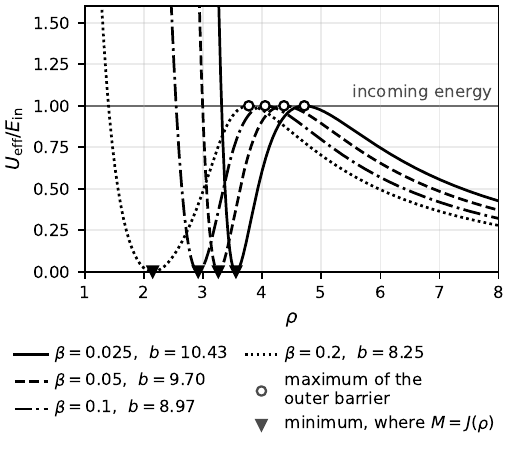}
\caption{The effective potential $U_{\rm eff}$ of Eq.~\eqref{eq:veff} with the first-order metric at the capture thresholds of four speeds, in units of the incoming energy $E_{\rm in}$ of Eq.~\eqref{eq:incoming}.
The angular momentum $M$ of Eq.~\eqref{eq:incoming} is evaluated at the threshold impact parameter,
so the incoming energy (horizontal line) equals the maximum of the outer barrier.}
\label{fig:wells}
\end{figure}
Figure~\ref{fig:wells} shows the effective potential at the capture thresholds of four speeds. A pair that crosses the barrier loses a small amount of energy to the fields inside the well. If the energy lost exceeds the excess of the incoming energy over the maximum of the barrier, the pair cannot cross the barrier again and is captured. The loss is small, so capture occurs only just below the threshold. Farther below the threshold, the pair passes through the well and escapes, and above the threshold it turns around outside the barrier (Table~\ref{tab:threshold}).

Table~\ref{tab:bcap} compares the simulations with the predicted thresholds. At each of the three speeds at which capture was sought, the largest impact parameter at which the simulated pair is captured lies just below the threshold of the first-order metric. That pair has radiated more energy than it had above the barrier, so it cannot escape. The threshold of the leading-order metric lies below the impact parameter of every captured pair. Just below the threshold a few pairs pass through the well several times and then escape, because the fields return part of the energy to the motion. At $\beta=0.15$ two pairs escape after exactly two passes, between pairs that are captured (Table~\ref{tab:threshold}).

The threshold is computed with the angular momentum $M$ of Eq.~\eqref{eq:incoming}, which the effective Lagrangian assigns to a pair whose zeros arrive with the speed and impact parameter of the simulation. The angular momentum $L$ of the field of two boosted vortices agrees with $M$ only to second order in $\beta$. With $L$ in place of $M$ the threshold of the first-order metric lies below the impact parameter of every captured pair, as that of the leading-order metric does. The two thresholds differ by $0.05$ to $0.17$, a difference of third order in $\beta$, beyond the order to which the effective Lagrangian is derived.

\subsection{The bound orbit of the captured pair}
\label{sec:boundorbit}
\begin{table}[tbp]\centering\footnotesize\setlength{\tabcolsep}{4pt}
\begin{tabular}{p{1.9cm}ccc}
\toprule
& field & \shortstack{leading-order\\metric} & \shortstack{first-order\\metric}\\
\midrule
outer turning\newline point $\rho_{\max}$ & $3.41\pm0.12$ & $3.29$ ($-4\%$) & $3.56$ ($+5\%$)\\
\addlinespace
period & $35.3\pm4.3$ & $38.5$ ($+9\%$) & $36.9$ ($+5\%$)\\
\addlinespace
precession per\newline oscillation & $+31^\circ\pm14^\circ$ & $+51^\circ$ ($+62\%$) & $+38^\circ$ ($+21\%$)\\
\bottomrule
\end{tabular}

\caption{The captured pair of the field theory ($\beta=0.2$, $b=8.2$) compared with the orbit
of Eq.~\eqref{eq:Leff} with the leading-order and with the first-order metric. The orbit has the
angular momentum of the two boosted vortices, $M=L=23.34$, and the incoming energy of Eq.~\eqref{eq:incoming},
$E_{\rm in}=0.251$. Each field entry is the mean over the first twelve oscillations, with its
standard deviation. For each metric the outer turning point is that of the coordinate $\mathbf X$, which lies within $0.1$ of the zeros of $\phi$ at that turning point. The number in parentheses is the difference between the value of each metric
and the field value, in percent of the field value.}
\label{tab:breather}
\end{table}
\begin{figure}[tbp]\centering
\includegraphics{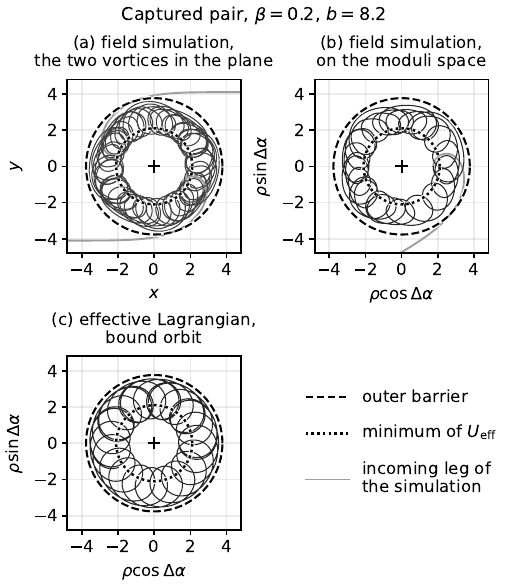}
\caption{The captured pair, followed to $t=900$. In (a) each vortex lies at distance $\rho$ from the
center of mass. The angle $\Delta\alpha$ is the change of $\alpha$ from the first closest approach. Panel (c) is the bound orbit of Eq.~\eqref{eq:Leff} with the first-order metric, in the coordinate $\mathbf X$.
Its angular momentum equals that of the two boosted vortices, $M=L=23.34$, and its energy is the incoming energy of
Eq.~\eqref{eq:incoming}, $E_{\rm in}=0.251$. Panel (c) has no incoming leg, because the effective
Lagrangian conserves energy and a pair arriving from large separation leaves again. The cross marks the
center of mass.}
\label{fig:breather2d}
\end{figure}
\begin{figure}[tbp]\centering
\includegraphics{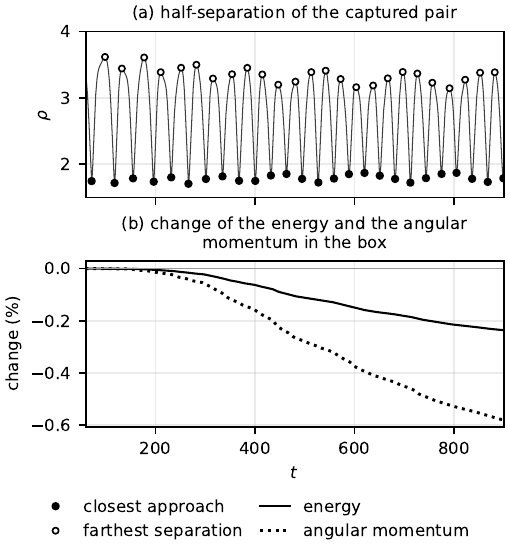}
\caption{The captured pair ($\beta=0.2$, $b=8.2$) over twenty-five oscillations. (a) The half-separation $\rho(t)$.
(b) The percent change in the total energy and in the total angular momentum of the field in the box.
Both changes are measured from the first closest approach, so the incoming leg is excluded.}
\label{fig:breatherspeed}
\end{figure}
Figure~\ref{fig:breather2d} shows the captured pair in the plane and on the moduli
space, beside the orbit of the effective Lagrangian at the angular momentum $L$ of the two boosted vortices and the incoming energy of Eq.~\eqref{eq:incoming}. The angular momentum of Eq.~\eqref{eq:incoming} is $23.12$. With that angular momentum the incoming energy lies above the barrier, because $b=8.2$ is below the threshold of $8.25$, and the first-order metric has no bound orbit. The capture threshold of Section~\ref{sec:veff} depends only on the incoming pair, and Eq.~\eqref{eq:incoming} gives its angular momentum. The captured pair is bound because it has lost energy and angular momentum to radiation, which the effective Lagrangian does not contain, so its energy and angular momentum after capture are not known. Its orbit is compared at $L$, which differs from the angular momentum of Eq.~\eqref{eq:incoming} only at third order in $\beta$. Each vortex executes a loop on every oscillation,
because the angular velocity $\dot\alpha$ changes sign where $M=J(\rho)$.

With this energy and angular momentum both metrics reproduce the outer turning point and the period of the captured pair to within $9\%$ (Table~\ref{tab:breather}). The inner turning point is not compared, because where the cores overlap the displacement of $\mathbf X$ from the zeros is not known. Both metrics place it at $\rho=1.35$, inside the inner turning point of the field near $1.77$. No simulated pair comes closer than $\rho=1.70$, so the simulations test the assumption of Section~\ref{sec:firstmass} only outside that separation. At that separation the spin is still close to its value at coincidence (Fig.~\ref{fig:lagfactor}c), so the simulations test the metric well inside the region where the cores overlap. The orbit is sensitive to the energy. With the exact energy of the two boosted vortices, $4\pi(\gamma-1)$, in place of $E_{\rm in}$, the period of the orbit of the first-order metric is longer by half and its precession is more than twice as large, because that energy lies just below the top of the barrier.

Over twenty-five oscillations the largest half-separation shrinks while the smallest stays near $1.79$ (Fig.~\ref{fig:breatherspeed}). Of the energy above the
two rest masses, $11.7\%$ is lost by $t=900$. The angular momentum of the pair falls by
$0.135$ while its energy falls by $0.030$, a ratio of about $4.5$. A radiated wave of frequency $\omega\ge1$ and
azimuthal number $\ell$ removes angular momentum and energy in the ratio
$\ell/\omega$, and $\ell$ is even because a half turn leaves the pair unchanged. Some of the radiation therefore has $\ell$ of $6$ or more. The angular momentum lost lowers the barrier by $0.0072$, about a quarter of the energy lost, so the pair
remains bound.

\section{Conclusion and outlook}
\label{sec:conclusion}
We have computed the effective Lagrangian of two slowly moving self-dual Chern--Simons--Higgs vortices at every separation. The static fields alone give two unequal masses, while the first-order masses, computed separately for the zeros of $\phi$, agree to within $0.3\%$, as a symmetry of the field equations predicts, so for the zeros one mass that depends on the separation describes both motions of the pair. With no adjustable parameter, the equations of motion reproduce the scattering angles of the full field theory to within $0.05^\circ$ at the two lowest speeds, and the predicted capture threshold lies within $0.02$ of the largest impact parameter at which the simulated pair is captured.

The metric has the same form as for Abelian Higgs vortices~\cite{Samols}, but the Abelian Higgs model has no Magnus term, and so no bound orbits of this kind. Here the bound orbit exists only because the spin depends on the separation, and capture requires the motion to lose energy to the fields. Any moduli-space metric for Chern--Simons--Higgs vortices obtained from the static fields alone must be corrected for the first-order deformation. For Abelian Higgs vortices, whose gauge field has the Maxwell action, Manton's approximation gives the whole inertia at leading order. For a gauge field whose action is the Chern--Simons term alone, Manton's approximation gives only about a third of the inertia, because the first-order deformation of the gauge field contributes to the inertia at the same order as the translation of the static field~\cite{KimLee,Dziarmaga1995}.

For distant vortices we have derived the interaction Lagrangian. It contains one number, the constant $\Lambda$ of the far field of a single vortex, and yields the spin, the mass and the low-speed capture threshold in closed form. At $\rho=5$ the first-order mass is within $0.02\%$ of $4\pi$, as the interaction Lagrangian requires, while the leading-order radial mass is $2.1\%$ above $4\pi$. The closed forms therefore test the first-order deformation without reference to the simulations.

Abelian Higgs vortices at critical coupling scatter through a right angle in a slow head-on
collision~\cite{Ruback,Samols,MRS,MRSproc}. A slow head-on pair of Chern--Simons--Higgs vortices turns around at finite
separation, and a slow pair at larger impact parameter can be captured. Kinks and antikinks of $\phi^4$ theory also
capture one another in collisions below a critical speed~\cite{CSW1983}.

The moduli-space approximation is an expansion in the velocity of the cores.
The approximation is least accurate for the bound orbit, where the coordinate $\mathbf X$ reaches a speed of $0.45$ at the inner turning point. Below $\rho\approx1.7$ the metric is untested, because no simulated pair comes closer. The effective Lagrangian itself keeps slow pairs away from coincidence. In it a pair reaches coincidence only at a speed above $\beta=0.2$, where Section~\ref{sec:scatter} already finds the approximation at the limit of its validity. An expansion about the coincident pair~\cite{Dziarmaga1994,Nesterov} therefore says nothing about how slow vortices collide. The approximation conserves energy, so it predicts the impact parameter at
which capture becomes possible but not whether capture occurs.

Four problems remain open. The bound orbit needs the effective Lagrangian at the next order in the velocity. The pairs that escape after exactly two passes are not explained. Each vortex has a shape mode, a radial oscillation of frequency $0.424$, which may store energy in one pass and return it in the next. The quantized dynamics on the moduli
space has not been examined. The nontopological solitons of the symmetric vacuum~\cite{Dunne99}, whose fields decay as a power of the distance, have no
computed moduli-space metric.

\begingroup\renewenvironment{table}[1][]{\begin{table*}[tbp]}{\end{table*}}
\begin{table}[h]\centering\footnotesize
\setlength{\tabcolsep}{3.2pt}
\begin{tabular}{r ccc ccc ccc ccc}
\toprule
&\multicolumn{3}{c}{$\beta=0.025$}&\multicolumn{3}{c}{$\beta=0.05$}&\multicolumn{3}{c}{$\beta=0.1$}&\multicolumn{3}{c}{$\beta=0.2$}\\
\cmidrule(lr){2-4}\cmidrule(lr){5-7}\cmidrule(lr){8-10}\cmidrule(lr){11-13}
$b$&field&LO&FO&field&LO&FO&field&LO&FO&field&LO&FO\\
\midrule
$-8.4$&35.22&34.84&35.22&26.74&26.32&26.76&19.05&18.61&19.14&12.70&12.67&13.00\\
$-7.2$&53.19&52.52&53.19&44.55&43.62&44.56&35.69&34.65&35.77&26.83&26.26&27.09\\
$-6.0$&71.69&70.76&71.68&63.93&62.46&63.93&55.44&53.45&55.46&45.55&43.99&45.78\\
$-4.8$&89.98&88.78&89.96&83.49&81.47&83.48&76.09&73.00&76.06&66.32&63.05&67.56\\
$-3.6$&107.90&106.48&107.87&102.76&100.25&102.74&96.68&92.50&96.70&87.99&82.25&90.54\\
$-2.4$&125.50&123.89&125.47&121.71&118.80&121.68&117.00&111.81&117.15&110.08&101.39&112.81\\
$-1.2$&142.93&141.19&142.89&140.48&137.24&140.45&137.13&131.09&137.41&132.11&120.70&134.08\\
$0.0$&160.37&158.54&160.33&159.26&155.79&159.24&157.27&150.61&157.65&153.68&140.66&154.76\\
$+1.2$&178.03&176.17&177.99&178.32&174.75&178.31&177.74&170.79&178.12&175.29&161.77&175.40\\
$+2.4$&196.18&194.33&196.14&197.97&194.44&197.98&198.98&192.07&199.25&198.91&184.82&196.67\\
$+3.6$&215.14&213.38&215.10&218.66&215.34&218.68&221.65&215.16&221.62&222.25&210.92&219.44\\
$+4.8$&235.39&233.80&235.36&241.03&238.13&241.05&246.69&241.15&246.19&254.45&242.17&245.15\\
$+6.0$&257.68&256.36&257.65&266.19&264.01&266.19&275.79&272.11&274.70&289.64&283.19&276.84\\
$+7.2$&283.38&282.48&283.35&296.41&295.45&296.39&313.02&313.17&311.36&338.06&350.46&323.99\\
\bottomrule
\end{tabular}
\caption{Scattering angles $\theta_{\rm sc}$ in degrees at fourteen impact parameters and four speeds, for the field simulation and for the equations of motion with the leading-order (LO) and the first-order (FO) metric. The masses of the leading-order metric are the static-field masses of Eq.~\eqref{eq:masses} multiplied by the constant $2.93$. The simulated angle is fitted while the distance between the cores grows from $16$ to $18$, and the other two are taken when the pair returns to $\rho=8$.}
\label{tab:scatter}
\end{table}
\endgroup
\section*{Data availability}
The solver for
the first-order deformation with its results at every separation, the moduli-space metric, the effective equations of motion, and the simulation output
from which the figures are drawn are available on Zenodo~\cite{StrilkaZenodo2026}. The code is released under the MIT
license and the data under the Creative Commons Attribution 4.0 license. The scripts that reproduce every figure and every table from the data are included. The deposit also contains the computer-algebra checks of every numbered equation and a step-by-step derivation of every displayed equation, both written by Claude (Anthropic).

The field-theory solver that produced the trajectories is not included. It is described in
Section~\ref{sec:fieldsim} and is available from the
author on request.

\section*{AI Use Disclosure}

Claude (Anthropic), most recently Claude Opus 5.5, wrote code to solve the first-order deformation equations, to evolve the field theory in time, and to draw the figures. It also checked all equations symbolically and suggested edits to the text. The author conceived this study, chose the method for computing the moduli-space metric, and validated all results and work.

\begin{acknowledgments}
The author thanks Colleen Strilka for assistance with manuscript preparation.
\end{acknowledgments}

\newcounter{eqmain}\setcounter{eqmain}{\value{equation}}
\appendix
\counterwithout{equation}{section}\setcounter{equation}{\value{eqmain}}\renewcommand{\theequation}{\arabic{equation}}

\section{The linearized field equations}
\label{app:lin}
This appendix gives the field equations and the rows of $K$ and $T$ of Eq.~\eqref{eq:twogroups}. The field equations of Eq.~\eqref{eq:L} are the equation for $\phi$, the two Amp\`ere laws and Gauss's law,
\begin{equation}
\begin{aligned}
&-2\big(D_0D_0\phi-D_iD_i\phi+V'\phi\big)=0 ,\\
&2\,\mathrm{Im}\big(\bar\phi\,D_i\phi\big)+\kappa\,\eps_{ij}\big(\pa_jA_0-\pa_tA_j\big)=0 ,\\
&\kappa B+2f^2A_0-2\,\mathrm{Im}\big(\bar\phi\,\pa_t\phi\big)=0 ,
\end{aligned}
\label{eq:fieldeqs}
\end{equation}
with $V'=dV/d|\phi|^2=(f^2-1)(3f^2-1)/\kappa^2$. The terms of Eq.~\eqref{eq:twogroups} with no time
derivative and one factor of the deformation are
\begin{equation}
\begin{aligned}
(K\Delta)_\phi&=2\big[D_iD_i\Delta\phi-2i\,\Delta A_i\,D_i\phi-i(\pa_i\Delta A_i)\phi\\
&\qquad+A_0^2\Delta\phi+2A_0\Delta A_0\,\phi-V'\Delta\phi\\
&\qquad-2V''\,\mathrm{Re}\big(\bar\phi\,\Delta\phi\big)\phi\big] ,\\
(K\Delta)_i&=2\,\mathrm{Im}\big(\overline{\Delta\phi}\,D_i\phi+\bar\phi\,D_i\Delta\phi\big)\\
&\qquad-2f^2\Delta A_i+\kappa\,\eps_{ij}\pa_j\Delta A_0 ,\\
(K\Delta)_0&=\kappa\,\eps_{ij}\pa_i\Delta A_j+2f^2\Delta A_0\\
&\qquad+4A_0\,\mathrm{Re}\big(\bar\phi\,\Delta\phi\big) ,
\end{aligned}
\label{eq:Krows}
\end{equation}
with $V''=(6f^2-4)/\kappa^2$. The terms with a time derivative are
\begin{equation}
\begin{aligned}
T_\phi&=-2\big(\pa_t^2-2iA_0\pa_t\big)(\phi+\Delta\phi)\\
&\qquad+2i\phi\,\pa_t(A_0+\Delta A_0) ,\\
T_i&=-\kappa\,\eps_{ij}\pa_t(A_j+\Delta A_j) ,\\
T_0&=-2\,\mathrm{Im}\big(\bar\phi\,\pa_t(\phi+\Delta\phi)\big) .
\end{aligned}
\label{eq:Trows}
\end{equation}
The row $T_\phi$ arises from $-2D_0D_0\phi$ with $D_0=\pa_t-iA_0$. For a set of functions
$u=(u_\phi,u_i,u_0)$ the operators of Eq.~\eqref{eq:Texpand} act as
\begin{gather*}
T^{(1)}u=\big(4iA_0u_\phi+2i\phi\,u_0,\ -\kappa\,\eps_{ij}u_j,\ -2\,\mathrm{Im}(\bar\phi\,u_\phi)\big),\\
T^{(2)}u=\big(-2u_\phi,\ 0,\ 0\big) ,
\end{gather*}
so that $T^{(1)}$ contains the terms of Eq.~\eqref{eq:Trows} with one time derivative and $T^{(2)}$ the
term with two.

For any two sets of functions $\zeta$ and $\Delta$,
\[
\begin{aligned}
\zeta\cdot K\Delta-\Delta\cdot K\zeta&=\pa_iW_i ,\\
W_i&=2\,\mathrm{Re}\big(\bar\zeta_\phi\,D_i\Delta\phi-\overline{\Delta\phi}\,D_i\zeta_\phi\big)\\
&\qquad+2\big[\Delta A_i\,\mathrm{Im}(\bar\zeta_\phi\,\phi)-\zeta_i\,\mathrm{Im}(\overline{\Delta\phi}\,\phi)\big]\\
&\qquad+\kappa\,\eps_{ij}\big(\zeta_0\,\Delta A_j-\Delta A_0\,\zeta_j\big) .
\end{aligned}
\]
In $W_i$ the term in $D_i$ arises from the two covariant derivatives in the equation for $\phi$, the
term in square brackets from the terms that couple $\phi$ to $A_i$, and the term in $\kappa$ from the
Chern--Simons term. The terms of Eq.~\eqref{eq:Krows} without derivatives are symmetric in $\zeta$ and
$\Delta$ and cancel in the difference.

\section{The first-order form of the field equations}
\label{app:form}
Let $h_0$ and $h_+$ be the two functions of Section~\ref{sec:firstmass},
\[
h_0=D_0\phi+\frac i\kappa\,(f^2-1)\,\phi,\qquad h_+=(D_1+iD_2)\phi .
\]
The argument of Section~\ref{sec:firstmass} rests on the form their equations take. Gauss's law and the Amp\`ere laws turn the equation for $\phi$ into
\begin{equation}
\begin{aligned}
D_0h_0&=(D_1-iD_2)h_++\frac i\kappa\,(3f^2-1)\,h_0 ,\\
D_0h_+&=(D_1+iD_2)h_0-\frac i\kappa\,(3f^2-1)\,h_+ .
\end{aligned}
\label{eq:firstorderform}
\end{equation}
The first line combines the equation for $\phi$ with Gauss's law, and the second line follows from the Amp\`ere laws. For slow motion $h_0$ and $h_+$ are of first order in
the velocity, and every other factor takes its static value. The equations are then linear in $h_0$ and $h_+$, and they do not contain the complex conjugate
of either. Reference~\cite{LeeMin1995} gives the linearized equations in an equivalent form.

The functions $ih_0$ and $ih_+$ solve the same linear equations. They belong to a motion of the pair, because $h_0$ and $h_+$ determine the fields. In this appendix $\Delta$ is the departure of the fields from a static pair held fixed, so it includes the displacements of the zeros. At $\kappa=2$, in the gauge in which the phase of $\phi$ keeps
its static form,
\begin{equation}
\begin{gathered}
\pa_t\,\Delta\ln f^2=2\,\mathrm{Re}\frac{h_0}\phi,\\
\Delta A_0=\half f^2\,\Delta\ln f^2-\mathrm{Im}\frac{h_0}\phi ,\\
\Delta A_1+i\Delta A_2=i\Big[\frac{h_+}\phi-\half(\pa_1+i\pa_2)\,\Delta\ln f^2\Big] .
\end{gathered}
\label{eq:dlnf}
\end{equation}
Gauss's law then determines $\Delta\ln f^2$,
\begin{equation}
\begin{split}
\big[\nabla^2-f^2(2f^2-1)\big]\,\Delta\ln f^2&=2\,\mathrm{Re}\Big[(\pa_1-i\pa_2)\frac{h_+}\phi\Big]\\
&\quad-2\,\mathrm{Im}\big(\bar\phi\,h_0\big) .
\end{split}
\label{eq:recover}
\end{equation}
The lowest eigenvalue of $-\nabla^2+f^2(2f^2-1)$ is positive at every separation computed, so
Eq.~\eqref{eq:recover} has one solution that vanishes at infinity for given displacements of the zeros. The displacements change at the velocities given by $h_0$, and by Eq.~\eqref{eq:firstorderform} the solution then has the time derivative that Eq.~\eqref{eq:dlnf} requires.

\section{Tables of scattering angles and capture runs}
\label{app:scattertables}
Table~\ref{tab:scatter} lists the scattering angles of the field simulation and of the equations of
motion at every impact parameter and speed of Section~\ref{sec:scatter}. Table~\ref{tab:threshold}
lists runs near the capture thresholds at $\beta=0.1$ and $0.15$ of Section~\ref{sec:veff}.

\begin{table}[htbp]\centering\footnotesize\setlength{\tabcolsep}{4pt}
\begin{tabular}{c c c r r l c}
\toprule
$b$ & $\rho_{\min}$ & $t_{\min}$ & loss & margin & outcome & $t_{\rm out}$\\
\midrule
\multicolumn{7}{l}{$\beta=0.10$}\\
$8.70$ & $2.59$ & $113$ & $+9.6$ & $+41.0$ & escapes & $240$\\
$8.80$ & $2.59$ & $120$ & $+9.2$ & $+26.0$ & escapes & $256$\\
$8.90$ & $2.58$ & $133$ & $+8.9$ & $+10.8$ & escapes & $300$\\
$8.91$ & $2.58$ & $136$ & $+8.8$ & $+9.2$ & escapes & $320$\\
$8.92$ & $2.57$ & $435$ & $+4.6$ & $+7.7$ & escapes & $596$\\
$8.93$ & $2.57$ & $234$ & $+1.3$ & $+6.2$ & escapes & $390$\\
$8.94$ & $2.55$ & $356$ & --- & $+4.6$ & captured & ---\\
$8.95$ & $2.55$ & $297$ & --- & $+3.1$ & captured & ---\\
$8.96$ & $2.55$ & $489$ & --- & $+1.5$ & captured & ---\\
$8.97$ & $4.06$ & $113$ & $0.0$ & $0.0$ & turns outside & ---\\
$9.00$ & $4.14$ & $102$ & $0.0$ & $-4.7$ & turns outside & ---\\
$9.10$ & $4.28$ & $94$ & $0.0$ & $-20.3$ & turns outside & ---\\
\addlinespace
\multicolumn{7}{l}{$\beta=0.15$}\\
$8.30$ & $2.22$ & $77$ & $+41.4$ & $+88.0$ & escapes & $168$\\
$8.40$ & $2.21$ & $83$ & $+38.8$ & $+52.7$ & escapes & $183$\\
$8.48$ & $2.14$ & $245$ & --- & $+24.2$ & captured & ---\\
$8.49$ & $2.19$ & $151$ & $+5.5$ & $+20.6$ & escapes & $254$\\
$8.50$ & $2.20$ & $95$ & $+8.5$ & $+17.0$ & escapes & $260$\\
$8.52$ & $2.14$ & $243$ & --- & $+9.8$ & captured & ---\\
$8.53$ & $2.16$ & $627$ & --- & $+6.2$ & captured & ---\\
$8.54$ & $3.85$ & $78$ & $0.0$ & $+2.6$ & turns outside & ---\\
$8.60$ & $3.99$ & $65$ & $0.0$ & $-19.2$ & turns outside & ---\\
\bottomrule
\end{tabular}
\caption{Threshold runs at $\beta=0.1$ and $0.15$. The columns $\rho_{\min}$ and $t_{\min}$ give the half-separation and the time of closest approach. The loss is the energy the motion of the pair loses, $E_{\rm in}[1-(v_{\rm out}/v_{\rm in})^2]$. Each speed is a straight-line fit to the tracked zeros while the cores are $14$ to $17$ apart. The margin is $E_{\rm in}$ minus the maximum of the outer barrier of $U_{\rm eff}$ with the first-order metric. Both are in units of $10^{-4}$. A pair has crossed the barrier when its closest approach lies more than $0.3$ inside the barrier. The escape time $t_{\rm out}$ is the time at which the cores are $20$ apart on the outgoing leg. A captured pair has not separated again by $t=900$, so it has neither an escape time nor a measured loss. At $b=8.92$ the loss and $t_{\rm out}$ change with the lattice spacing. With spacing $0.128$ they are $7.0$ and $618$, and the pair still escapes.}
\label{tab:threshold}
\end{table}

\renewcommand{\bibsection}{\par{\centering\rule{0.5\columnwidth}{0.8pt}\par}\vspace{8pt}}
\bibliographystyle{apsrev4-2}
\bibliography{strilka_physics}

\end{document}